\documentclass[journal,12pt,onecolumn]{IEEEtran}
\usepackage{amsmath,amssymb,amsthm}
\usepackage[a4paper,scale=0.85]{geometry}
\usepackage{booktabs,cite}
\usepackage{xcolor}
\usepackage[hidelinks]{hyperref}
\hypersetup{pdftitle={Exact Maximal Lengths of MDS Elliptic Codes over All Finite Fields},
  pdfauthor={Haojie Chen, Chuangqiang Hu, and Guorui Ma}}
\newtheorem{theorem}{Theorem}
\newtheorem{lemma}[theorem]{Lemma}
\newtheorem{proposition}[theorem]{Proposition}
\newtheorem{corollary}[theorem]{Corollary}
\theoremstyle{definition}
\newtheorem{example}[theorem]{Example}
\newtheorem{remark}[theorem]{Remark}
\newcommand{\Fq}{\mathbb F_q}
\newcommand{\Neven}{N_{\max}^{\mathrm{even}}(q)}
\newcommand{\MEC}{\operatorname{MEC}}
\newcommand{\Supp}{\operatorname{Supp}}
\newcommand{\gsum}{\operatorname{sum}}
\newcommand{\abs}[1]{\lvert#1\rvert}

\allowdisplaybreaks[1]

\begin{document}
\title{Exact Maximal Lengths of MDS Elliptic Codes over All Finite Fields}
\author{Haojie Chen, Chuangqiang Hu, and Guorui Ma%
\thanks{Haojie Chen and Chuangqiang Hu are with
Sun Yat-sen University, Guangzhou 510275, China
(e-mail: chenhj69@mail2.sysu.edu.cn;
huchq5@mail.sysu.edu.cn).}%
\thanks{Guorui Ma is with the Shanghai Institute for
Mathematics and Interdisciplinary Sciences (SIMIS)
and the Research Institute of Intelligent Complex
Systems, Fudan University, Shanghai 200433, China
(e-mail: mgr18@tsinghua.org.cn).}%
}
\maketitle

\begin{abstract}
Let $\MEC(k,q)$ denote the maximal length of a nontrivial
$q$-ary maximum distance separable (MDS) elliptic code
of dimension $k$, and let $\MEC^*(k,q)$ denote the
corresponding maximum when the defining divisor is
supported entirely on $\Fq$-rational points.
In this paper, we determine both $\MEC(k,q)$ and $\MEC^*(k,q)$ for every finite
field and every admissible dimension.
Let $\Neven$ denote the maximal even value of
$\abs{E(\Fq)}$ as $E$ ranges over all elliptic
curves over $\Fq$.
For $q\ge47$ and $3\le k\le\Neven/2-3$, we prove that
$\MEC(k,q)=\Neven/2$, while $\MEC^*(k,q)$ equals
$\Neven/2$ for odd $k$ and $\Neven/2-1$ for even $k$.
Moreover, every evaluation set attaining length
$\Neven/2$ in this dimension range is a coset of an
index-two subgroup on an elliptic curve with $\Neven$ rational
points.
For $q\ge47$, we also determine
$\MEC(2,q)=\MEC^*(2,q)$ and establish
$\MEC(k,q)=\MEC^*(k,q)=k+2$ for
$\Neven/2-2\le k\le\MEC(2,q)-2$.
Exhaustive computations for $q<47$ complete the
classification and identify exactly five exceptional
pairs $(q,k)$ with $k\ge3$.
\end{abstract}
\section{Introduction}\label{sec:introduction}

A linear $[n,k,d]_q$ code over $\Fq$ is maximum distance separable
(MDS) if its minimum distance attains the Singleton bound, namely
\[
 d=n-k+1.
\]
Determining the possible lengths of MDS codes is a fundamental problem
in coding theory. Let $M(k,q)$ denote the maximal length of a
nontrivial $q$-ary linear MDS code of dimension $k$. The classical MDS
main conjecture~\cite{MacWilliamsSloane} predicts that, for $q>k$,
\[
 M(k,q)=
 \begin{cases}
  q+2,&q\text{ is even and }k\in\{3,q-1\},\\
  q+1,&\text{otherwise}.
 \end{cases}
\]
This conjecture has an equivalent formulation in terms of arcs in
finite projective spaces. If $q=p^e$ with $p$ prime, Ball~\cite{Ball12}
proved it for $k\le p$. Ball and De Beule~\cite{BDB12} extended this
result to $k\le2p-2$ over proper extension fields. For odd square
fields, Ball and Lavrauw~\cite{BL18} proved the conjecture for $k\le\sqrt q-\frac{\sqrt q}{p}+2$.
More recently, Fan~\cite{Fan26} established new dimension ranges in
odd characteristic. In a recent preprint, Chen and
Huang~\cite{CHMDS26} reported a proof of the MDS
conjecture in even characteristic. The general odd-characteristic
problem remains open outside the known ranges.

For codes arising from algebraic curves, additional algebraic
restrictions can substantially reduce the maximal length of MDS codes. 
Munuera~\cite{Munuera92}, Hao Chen~\cite{HChen94}, and Chen and
Yau~\cite{ChenYau97} studied the MDS conjecture for algebraic geometry codes.
Upper bounds on the length are known for genus two~\cite{HJChen26}
and higher genera~\cite{ChenHuMa26,DuanHan26}.
For constructions of MDS codes,
see~\cite{WLLZ26,ZCPZZ26,MST26,HChen24,HuMa26}.

We consider
the genus-one case. Let $E$ be an elliptic curve over $\Fq$, let
$\mathcal D$ be a set of $n$ distinct $\Fq$-rational points on $E$,
and let $\mathcal G$ be an $\Fq$-rational divisor whose support is
disjoint from $\mathcal D$. Evaluating the functions in
$\mathcal L(\mathcal G)$ at the points of $\mathcal D$ gives the
elliptic code $C(E,\mathcal D,\mathcal G)$. If
$0<\deg\mathcal G<n$, its dimension is $k=\deg\mathcal G$. We
restrict attention to nontrivial codes, meaning that
\[
 2\le k\le n-2.
\]

Following Chen, Hu, Huang, and Zhao~\cite{CHHZ}, let $\MEC(k,q)$
denote the maximal length of a nontrivial $q$-ary MDS elliptic code of
dimension $k$, where $E$ ranges over all elliptic curves over $\Fq$.
Define $\MEC^*(k,q)$ in the same way under the restriction that the
support of $\mathcal G$ consists entirely of $\Fq$-rational points.
Thus, for $\MEC(k,q)$, no restriction is imposed on $\mathcal G$, and
its support may contain places of degree greater than one. The
coefficients of $\mathcal G$ may be arbitrary integers in both
definitions.

The length problem for elliptic codes has been studied through both
function-field methods and the group structure of $E(\Fq)$. Li, Wan,
and Zhang~\cite{LWZ} related the minimum distance of an elliptic code
to sums of distinct rational points, thereby connecting the MDS
condition with restricted sumsets in a finite abelian group. Using
this approach, Han and Ren~\cite{HR23} proved
\[
 \MEC(k,q)\le\frac{q+1}{2}+\sqrt q
 \qquad\text{for }q\ge289,\quad
 3\le k\le\frac{q+1-2\sqrt q}{10}.
\]
Equality holds when $q$ is an odd square and $k$ is odd. Their
subsequent work~\cite{HR24} established dimension-dependent bounds
with leading term $q/2$ for a wider range of dimensions.

For $q\ge289$ and $3\le k\le\frac{q+1-2\sqrt q}{10}$,
Chen et al.~\cite{CHHZ} determined $\MEC(k,q)$ and $\MEC^*(k,q)$
exactly, showing in particular that
\[
 \MEC^*(k,q)=\MEC(k,q)-1
\]
for even dimensions. On a fixed curve, they also characterized the
extremal evaluation sets: under their hypotheses, every evaluation
set attaining the maximal length is a coset of an index-two subgroup
of $E(\Fq)$. This characterization requires
$k\le\abs{E(\Fq)}/10$. More generally, Chen and
Huang~\cite[Theorem~32]{CH} proved that an MDS elliptic code on a
fixed curve with $N=\abs{E(\Fq)}$ satisfies $n\le\frac N2$
for $q\ge47089$ and $3\le k\le n-3$. Han and
Ren~\cite[Corollary~1.7]{HR26} extended this bound to $q>655$ and
obtained a stronger estimate for curves with an odd number of rational points. For even-order
groups, the covering problem underlying these arguments goes back to
Roth and Lempel~\cite{RL}.

These results leave two basic questions. First, can $\MEC(k,q)$ and
$\MEC^*(k,q)$ be determined exactly for every prime power $q$ and
every admissible dimension $k$? Second, for which prime powers $q$ is the evaluation
set of every MDS elliptic code of length $n=\MEC(k,q)$
and dimension $3\le k\le n-3$ necessarily a coset
of an index-two subgroup of $E(\Fq)$?

This paper answers both questions. For every prime power $q\ge47$,
we determine $\MEC(k,q)$ and $\MEC^*(k,q)$ for every admissible
dimension without computer calculations. A computer-assisted proof
for $q<47$ completes the classification and yields exactly five
exceptional pairs $(q,k)$. We also determine the precise ranges in
which the general formulas hold and prove that the index-two coset
property holds for every prime power $q\ge16$ but fails at $q=13$.

\subsection{Main Results for $q\ge47$}

Let $q=p^e\ge47$ be a prime power. Denote by $\Neven$ the maximal even
value of $\abs{E(\Fq)}$ among all elliptic curves $E$ over $\Fq$.
Table~\ref{tab:orders} gives $\Neven$ in terms of $q$, using the four
cases of~\cite{CHHZ}; its proof is recalled
in Lemma~\ref{lem:neven}. The remaining point-count estimates needed
in this paper are proved in Lemma~\ref{lem:orders}.

\begin{table}[!ht]
\caption{The maximal even value of $\abs{E(\Fq)}$ for $q=p^e$}
\label{tab:orders}
\centering\small
\renewcommand{\arraystretch}{1.24}
\setlength{\tabcolsep}{8pt}
\begin{tabular}{@{}lcll@{}}
\toprule
Case & $q+1+\lfloor2\sqrt q\rfloor$ & Additional condition & $\Neven$\\
\midrule
(E1) & Even & $p,e$ odd and $p\mid\lfloor2\sqrt q\rfloor$
  & $q-1+\lfloor2\sqrt q\rfloor$\\
(E2) & Even & Otherwise
  & $q+1+\lfloor2\sqrt q\rfloor$\\
(O1) & Odd & $p$ odd and $p\mid(1-\lfloor2\sqrt q\rfloor)$
  & $q-2+\lfloor2\sqrt q\rfloor$\\
(O2) & Odd & $p=2$ or $p\nmid(1-\lfloor2\sqrt q\rfloor)$
  & $q+\lfloor2\sqrt q\rfloor$\\
\bottomrule
\end{tabular}
\end{table}

The following theorem determines $\MEC(k,q)$ and $\MEC^*(k,q)$ for every
admissible dimension.

\begin{theorem}\label{thm:main}
Let $q\ge47$ be a prime power. For dimension two,
\begin{equation}\label{eq:dimtwo}
 \MEC(2,q)=\MEC^*(2,q)=
 \begin{cases}
 \Neven/2+2,&\text{in Case (O1), or if $q$ is odd and $4\mid\Neven$},\\
 \Neven/2+1,&\text{otherwise}.
 \end{cases}
\end{equation}
For every integer $k\ge3$, the values of $\MEC(k,q)$ and
$\MEC^*(k,q)$ are given in Table~\ref{tab:main}. In both the
restricted and unrestricted settings, a nontrivial MDS elliptic code
of dimension $k$ exists if and only if
\[
 2\le k\le\MEC(2,q)-2.
\]
For each such dimension $k$, every
integer $n$ with $ k+2\le n \le \MEC(k,q)$ is attained when no restriction
is imposed on $\mathcal G$, and every
integer $n$ with $ k+2\le n \le \MEC^*(k,q)$ is attained under the
restriction that the support of $\mathcal G$ consists entirely of
$\Fq$-rational points.
\end{theorem}

\begin{table}[!ht]
\caption{Maximal lengths of MDS elliptic codes for fixed $q\ge47$ and
$k\ge3$}
\label{tab:main}
\centering\normalsize
\renewcommand{\arraystretch}{1.30}
\setlength{\tabcolsep}{10pt}
\begin{tabular}{@{}lcc@{}}
\toprule
Dimension $k$ & $\MEC(k,q)$ & $\MEC^*(k,q)$\\
\midrule
$3\le k\le\Neven/2-3$, $k$ odd & $\Neven/2$ & $\Neven/2$\\
$3\le k\le\Neven/2-3$, $k$ even & $\Neven/2$ & $\Neven/2-1$\\
$\Neven/2-2\le k\le\MEC(2,q)-2$ & $k+2$ & $k+2$\\
$k>\MEC(2,q)-2$ & \multicolumn{2}{c}{No nontrivial MDS elliptic code}\\
\bottomrule
\end{tabular}
\end{table}

Thus the largest admissible dimension $k$ is
\[
 \MEC(2,q)-2=
 \begin{cases}
 \Neven/2,&\text{in the first case of~\eqref{eq:dimtwo}},\\
 \Neven/2-1,&\text{in the second case}.
 \end{cases}
\]
For $3\le k\le\Neven/2-3$, the two values differ exactly for even
dimensions:
\[
 \MEC^*(k,q)=\MEC(k,q)-1
 \qquad(k\text{ even}).
\]
For $\Neven/2-2\le k\le\MEC(2,q)-2$,
every nontrivial MDS elliptic code has length $k+2$,
and hence
\[
 \MEC(k,q)=\MEC^*(k,q)=k+2.
\]

Our argument also characterizes the evaluation sets attaining length
$\Neven/2$. If $3\le k\le n-3$ and an MDS elliptic code has length
$n=\Neven/2$, then $ \abs{E(\Fq)}=\Neven$,
and $\mathcal D$ is a coset of an index-two subgroup of $E(\Fq)$ (see Proposition~\ref{prop:equality}).
This characterization explains why $\MEC(k,q)$ and $\MEC^*(k,q)$
differ for even dimensions.

For a fixed elliptic curve $E$ with
$N=\abs{E(\Fq)}\ge9$, the maximal length of an MDS
elliptic code of dimension two on $E$ is
\[
 \frac{N+\abs{E(\Fq)[2]}}{2},
\]
both when no restriction is imposed on $\mathcal G$ and under the
restriction that its support consists entirely of $\Fq$-rational
points (see Proposition~\ref{prop:two}). Here $E(\Fq)[2]$ denotes the subgroup of rational points of
order dividing two. Maximizing this expression over all elliptic
curves over $\Fq$ yields~\eqref{eq:dimtwo}. The same construction
provides the codes of length $k+2$ required for the largest admissible
dimensions.


\subsection{Complete Classification for $q<47$}

For prime powers $q<47$, Theorem~\ref{thm:small} determines
$\MEC(k,q)$ and $\MEC^*(k,q)$ for every admissible dimension. For
$k\ge3$, exactly five pairs
\[
 (q,k)=(4,3),(5,3),(8,4),(9,4),(11,6)
\]
require corrections to the formulas in Table~\ref{tab:main}. Their
exact values are listed in Table~\ref{tab:small-exceptions}, and
explicit constructions attaining these values are given in
Section~\ref{sec:small}.

The formulas for $\MEC(k,q)$ in Table~\ref{tab:main} are valid for
every prime power $q\ge7$, while those for $\MEC^*(k,q)$ are valid for
every prime power $q\ge13$. The exceptions at $(5,3)$ and $(11,6)$
show that these two ranges cannot be extended to $q=5$ and $q=11$,
respectively. The characterization of evaluation sets in
Proposition~\ref{prop:equality} holds for every
prime power $q\ge16$ but fails at $q=13$,
as shown by Example~\ref{ex:small-rigidity}.

The proof for $q<47$ combines exhaustive computations with a
mathematical reduction showing that every possible counterexample is
included in the computation. Explicit elliptic curves, evaluation sets, and
defining divisors establish the corresponding bounds. The
complete argument and data for reproducing the computations are given in
Appendix~\ref{app:finite} and the computational supplement.



The paper is organized as follows. Section~\ref{sec:prelim} recalls
the necessary background on elliptic codes and restricted sumsets.
Section~\ref{sec:middle} determines $\MEC(k,q)$ and $\MEC^*(k,q)$
for $q\ge47$ and $3\le k\le\Neven/2-3$, and establishes the
index-two coset characterization of extremal evaluation sets.
Section~\ref{sec:end} treats dimension two and codimension two and
completes the proof of Theorem~\ref{thm:main}.
Section~\ref{sec:small} gives the complete classification for $q<47$,
including the five exceptional constructions and the counterexample
over $\mathbb F_{13}$. Section~\ref{sec:examples} presents numerical
examples and the application to dual codes.
Appendix~\ref{app:finite} contains the computer-assisted proof of
Theorem~\ref{thm:small}.

\section{Preliminaries}\label{sec:prelim}
In this section, we briefly recall the basic definitions concerning
elliptic codes, the restricted-sumset formulation of the MDS property,
and the results on rational points that will be required in the sequel.

\subsection{Algebraic Geometry Codes and Elliptic Curves}\label{subsec:agcodes}
Let $\Fq$ denote the finite field with $q$ elements and let $\overline{\mathbb{F}}_q$ be a fixed algebraic
closure of $\Fq$.
Let $E$ be an elliptic curve over $\Fq$. A place $P$ of the function
field $\Fq(E)$ is the maximal ideal of a discrete valuation ring
$\mathcal O_P\subseteq\Fq(E)$. Its degree is the degree of the
corresponding residue field $[\mathcal O_P/P:\Fq].$

The places of $\mathbb{F}_q(E)$ are in natural bijection with the Galois
orbits on $E(\overline{\mathbb{F}}_q)$. Under this correspondence, a
place of degree $d$ corresponds to an orbit consisting of $d$ distinct
conjugate points. In particular, degree-one places correspond precisely
to the $\mathbb{F}_q$-rational points on $E$. Throughout this paper, we
identify each place with its associated Galois orbit. 

An $\Fq$-rational divisor on $E$ is a formal sum
$ \mathcal G=\sum_P a_P[P]$, where the coefficients $a_P$ are integers with $a_P = 0$ for all but finitely many $P$.
Its degree and support are defined by
\[
 \deg\mathcal G=\sum_P a_P\deg P,\qquad
 \Supp(\mathcal G)=\{P:a_P\ne0\}.
\]
For $f\in\Fq(E)^\times$, let $v_P(f)$ denote the valuation of $f$ at
$P$. The principal divisor of $f$ is $(f)=\sum_P v_P(f)[P].$
The Riemann--Roch space associated with $\mathcal G$ is
\[
 \mathcal L(\mathcal G)
 =\{f\in\Fq(E)^\times:(f)+\mathcal G\ge0\}\cup\{0\}.
\]

Let $\mathcal D=\{P_1,\ldots,P_n\}$ be a set of distinct
$\Fq$-rational points on $E$, and suppose that
$\mathcal D\cap\Supp(\mathcal G)=\varnothing$. The elliptic code
associated with $\mathcal D$ and $\mathcal G$ is defined by 
\[
 C(E,\mathcal D,\mathcal G)
 =\{(f(P_1),\ldots,f(P_n)):f\in\mathcal L(\mathcal G)\}
 \subseteq\Fq^n.
\]
Thus its length is $n$. If $0<k=\deg\mathcal G<n$, then evaluation is
injective, and the Riemann--Roch theorem gives $\dim_{\Fq}\mathcal L(\mathcal G)=k$;
see~\cite[Ch.~II]{Stichtenoth}. Consequently,
$C(E,\mathcal D,\mathcal G)$ is an $[n,k,d]_q$ code. Every nonzero function in $\mathcal L(\mathcal G)$
vanishes at at most $k$ points of $\mathcal D$,
and hence $d\ge n-k$. Together with the Singleton bound, this yields
\[
 n-k\le d\le n-k+1.
\]
The code is MDS precisely when $d=n-k+1$. We consider nontrivial codes,
namely those satisfying $2\le k\le n-2$.

It is well known that the rational points $E(\Fq)$ form a finite abelian group~(see, e.g., \cite[Ch.~III]{Silverman}). Let $O$ denote its identity, $+$ the group addition,
and $mP$ the integer multiple of a point $P$ for
$m\in\mathbb Z$. Under the natural isomorphism
\[
 \operatorname{Pic}^0(E)(\Fq)\simeq E(\Fq),
\]
an $\Fq$-rational divisor $\mathcal G$ of degree $k$ determines a point
 $\gsum(\mathcal G)\in E(\Fq)$
corresponding to the class of $\mathcal G-k[O]$;
see~\cite[Ch.~III]{Silverman}. In particular, $\gsum([P])=P$ for every
$P\in E(\Fq)$. More generally, if the support of
$\mathcal G=\sum_P a_P[P]$ consists entirely of $\Fq$-rational points,
then
\[
 \gsum(\mathcal G)=\sum_P a_PP,
\]
where the sum on the right is taken in $E(\Fq)$.

\subsection{The MDS Criterion and Restricted Sumsets}
For a finite subset $A$ of an abelian group $G$, write
$\gsum(A)=\sum_{a\in A}a$. If $G=E(\Fq)$, regarding $A$ as the divisor $\sum_{a\in A}[a]$ makes
$\gsum(A)$ coincide with the group sum of a divisor introduced in Section~\ref{subsec:agcodes}.
We therefore use the same symbol $\gsum$ in both settings. 
The restricted $j$-sumset (or simply the $j$-sumset) of
$A$ is defined as
\[
 \Sigma_j(A)=
 \left\{\sum_{a\in S}a:S\subseteq A,\ \abs S=j\right\}.
\]
Since a subset and its complement in $A$ have total sum $\gsum(A)$,
these sumsets satisfy
\begin{equation}\label{eq:complement}
 \Sigma_{\abs A-j}(A)=\gsum(A)-\Sigma_j(A).
\end{equation}
We also write $G[2]:=\{ g\in G\ \mid 2g=0\}$.
The number of index-two subgroups is determined by the $2$-torsion
subgroup as follows.

\begin{lemma}[{\cite{CHHZ}}]
\label{lemma:order_two}
Let $G$ be a finite abelian group.
The number of index-two subgroups of $G$
equals $\abs{G[2]}-1$.
\end{lemma}
With the notation above, we can now state the following criterion for an elliptic code to be MDS.

\begin{lemma}[{\cite[Proposition~4.1]{LWZ}}]
\label{lem:criterion}
Let $n=\abs{\mathcal D}$ and $k=\deg\mathcal G$ with
$0<k<n$. Then the code $C(E,\mathcal D,\mathcal G)$
is MDS if and only if
$\gsum(\mathcal G)\notin\Sigma_k(\mathcal D)$.
\end{lemma}

Let $\MEC(k,q)$ denote the maximal length of a nontrivial $q$-ary MDS
elliptic code of dimension $k$. Define $\MEC^*(k,q)$ in the same fashion under the restriction
that the support of $\mathcal G$ consists entirely of $\Fq$-rational points.
In both definitions, the coefficients of $\mathcal G$ may be arbitrary
integers. These definitions immediately give
$\MEC^*(k,q)\le\MEC(k,q)$. Lemma~\ref{lem:criterion} also explains why
$\MEC^*(k,q)<\MEC(k,q)$ can occur: when no restriction is imposed on $\mathcal G$, a suitable
group sum can be represented using places of degree greater than one,
whereas under the restriction that the support of $\mathcal G$ consists
entirely of $\Fq$-rational points, it must be represented using only such $\Fq$-rational points.

\subsection{Some Results on the Rational Points of Elliptic Curves}
In this subsection, we introduce some well-known results on the $\Fq$-rational points of elliptic curves.
Let $E$ be an elliptic curve over $\mathbb{F}_q$ and 
write $N=\abs{E(\Fq)}$ as before. The Hasse--Weil bound gives
\begin{equation}\label{eq:Hasse}
 q+1-2\sqrt q \le N\le q+1+2\sqrt q.
\end{equation}
An elliptic curve is called maximal if its number of $\mathbb{F}_q$-rational points attains the upper bound $q + 1 + 2\sqrt{q}$.
For a positive integer $n$, let $E[n]$ denote the $n$-torsion subgroup of $E(\overline{\mathbb{F}}_q)$, consisting of points $P$ satisfying $nP = O$. The following lemma provides a bound on the size of $E[n]$.
\begin{lemma}[{\cite{Silverman}}]
\label{lem:groupstructure}
Let $E$ be an elliptic curve over $\mathbb{F}_q$. Then $|E[n]| \le n^2$.
\end{lemma}
For later use, we record the following standard description of the
group of rational points on an elliptic curve. For a positive integer $m$, let $C_m$ denote a cyclic
group of order $m$.

\begin{lemma}[{\cite{Ruck}}]
\label{lem:cyclicstructure}
Let $E$ be an elliptic curve over $\Fq$. Then
there exist positive integers $a$ and $b$
such that
\[
E(\Fq)\simeq
C_a
\oplus
C_b,
\]
where
$a\mid b
$ and $
a\mid(q-1).$

\end{lemma}

 Two elliptic curves over
$\mathbb{F}_q$ are isogenous over
$\Fq$ if and only if their groups of
$\mathbb{F}_q$-rational points have the same order.
The following lemma, due to Waterhouse, classifies the possible orders
of $E(\mathbb{F}_q)$ for elliptic curves $E$ over $\mathbb{F}_q$.

\begin{lemma}[{\cite[Theorem~4.1]{Waterhouse}}]
\label{lem:waterhouse}
Let $q=p^e$ be a prime power. The isogeny classes of elliptic curves
over $\Fq$ are in one-to-one correspondence with the integers $t$
satisfying $\abs t\le2\sqrt q$ and at least one of the following
conditions:
\begin{enumerate}
\item $\gcd(t,p)=1$;
\item $e$ is even and $t=\pm2\sqrt q$;
\item $e$ is even, $p\not\equiv1\pmod3$, and $t=\pm\sqrt q$;
\item $e$ is odd, $p=2$ or $3$, and $t=\pm p^{(e+1)/2}$;
\item $t=0$, and either $e$ is odd, or $e$ is even and
$p\not\equiv1\pmod4$.
\end{enumerate}
The corresponding curve has $q+1-t$ rational points. The first case
gives the ordinary curves, and the remaining cases give the
supersingular curves.
\end{lemma}

Denote by $\Neven$ the maximal even value of $\abs{E(\Fq)}$
among all elliptic curves $E$ over $\Fq$.
The value of $\Neven$ was determined for $q>27$ in
\cite{CHHZ}.
In fact, the argument of \cite{CHHZ} applies to all prime powers.
For completeness, we include the proof of Lemma~\ref{lem:neven}.

\begin{lemma}\label{lem:neven}
Let $q=p^e$ be a prime power.
The maximal even value $\Neven$ is given in
Table~\ref{tab:orders}.
\end{lemma}

\begin{proof}
Put $M=q+1+\lfloor2\sqrt q\rfloor$.
By the Hasse--Weil bound \eqref{eq:Hasse},
every elliptic curve $E$ over $\Fq$ satisfies
$\abs{E(\Fq)}\le M$.

Suppose first that $M$ is even.
The Frobenius trace corresponding to $M$ is
$t=-\lfloor2\sqrt q\rfloor$.
If $p=2$, then $t$ is odd, and hence $\gcd(t,p)=1$.
If $e$ is even, then $t=-2\sqrt q$.
In either case, Lemma~\ref{lem:waterhouse} implies
that $M$ is attainable, so $\Neven=M$.

It remains to consider the case where both $p$ and
$e$ are odd.
Since $M$ is even, $t$ is even.
If $p\nmid t$, then $M$ is attainable by
Lemma~\ref{lem:waterhouse}, and hence $\Neven=M$.
If $p\mid t$, then the nonzero even trace $t$
satisfies none of the conditions in
Lemma~\ref{lem:waterhouse}.
Thus $M$ is not attainable.
However, the trace corresponding to $M-2$ is
$t+2$, which is relatively prime to $p$.
Therefore, $M-2$ is attainable and $\Neven=M-2$.
This proves Cases \textnormal{(E1)} and \textnormal{(E2)}.

Suppose next that $M$ is odd.
The largest even integer in the Hasse interval
is $M-1$, whose corresponding Frobenius trace is
$t=1-\lfloor2\sqrt q\rfloor$.
If $p=2$, then $t$ is odd and hence $\gcd(t,p)=1$.
If $p$ is odd and $p\nmid t$, we also have
$\gcd(t,p)=1$.
In either case, $M-1$ is attainable by
Lemma~\ref{lem:waterhouse}, so $\Neven=M-1$.

It remains to consider the case where $p$ is odd
and $p\mid t$.
Since $M$ is odd, $t$ is even.
Moreover, $e$ must be odd, since $M$ is even whenever
$p$ is odd and $e$ is even.
Consequently, the nonzero even trace $t$ satisfies
none of the conditions in Lemma~\ref{lem:waterhouse}.
Thus $M-1$ is not attainable.
The trace corresponding to $M-3$ is $t+2$, which
is relatively prime to $p$.
Therefore, $M-3$ is attainable and $\Neven=M-3$.
This proves Cases \textnormal{(O1)} and \textnormal{(O2)}.
\end{proof}

The following lemma bounds $N=\abs{E(\Fq)}$ in terms of $\Neven$ and characterizes
when $N=\Neven+3$ is attained.
\begin{lemma}\label{lem:orders}
Let $q=p^e$ be a prime power. Every elliptic curve $E$ over $\Fq$ with $N=\abs{E(\Fq)}$ satisfies
$N\le\Neven+3$. An elliptic curve $E$ over $\Fq$ with $N=\Neven+3$ exists if and only if
$q$ satisfies Case \textnormal{(O1)} in Table~\ref{tab:orders}.
\end{lemma}
\begin{proof}

Put $M=q+1+\lfloor2\sqrt q\rfloor .$
By the Hasse--Weil bound~\eqref{eq:Hasse}, every elliptic curve $E$ over
$\Fq$ satisfies $N\le M$. To compare this upper bound with $\Neven$,
we use Table~\ref{tab:orders}, which gives
\[
\Neven+3-M=
\begin{cases}
1,&\text{in Case (E1)},\\
3,&\text{in Case (E2)},\\
0,&\text{in Case (O1)},\\
2,&\text{in Case (O2)}.
\end{cases}
\]
It follows that
\[
N\le M\le\Neven+3.
\]
Moreover, $M=\Neven+3$ exactly in Case (O1). Therefore, if an elliptic curve
satisfies $N=\Neven+3$, then $N=M$ and $q$ must satisfy Case (O1).

Conversely, suppose that $q$ satisfies Case (O1). Then
\[
\Neven+3=M=q+1+\lfloor2\sqrt q\rfloor,
\]
so the Frobenius trace corresponding to this point count is
\[
t=q+1-M=-\lfloor2\sqrt q\rfloor .
\]
The condition $p\mid(1-\lfloor2\sqrt q\rfloor)$ implies that
$\gcd(\lfloor2\sqrt q\rfloor,p)=1$ (otherwise $p$ would divide $1$),
and hence $\gcd(t,p)=1$.
Thus $t$ satisfies the first condition in
Lemma~\ref{lem:waterhouse}. Consequently, there exists an elliptic
curve over $\Fq$ with
\[
q+1-t=M=\Neven+3
\]
rational points, completing the proof.

\end{proof}

\subsection{A Coset Formula for $\gsum(\mathcal G)$}
The following lemma describes the values of $\gsum(\mathcal G)$ when
the support of $\mathcal G$ is contained in a prescribed set. This result will be used in Sections~\ref{sec:end} and~\ref{sec:small}.

\begin{lemma}\label{lem:divisorsums}
Let $\varnothing\ne B\subseteq G=E(\Fq)$, fix $z\in B$, and let $k$ be
an integer. An element $g\in G$ can be written as $\gsum(\mathcal G)$
for some degree-$k$ divisor $\mathcal G$ supported on $B$ if and only
if
\[
 g\in kz+\langle x-z:x\in B\rangle ,
\]where $\langle x-z:x\in B\rangle$ denotes the subgroup of $G$ generated
by the set $\{x-z:x\in B\}$.
\end{lemma}
\begin{proof}
Any degree-$k$ divisor $\mathcal G$ supported on $B$ can be written as
\[
 \mathcal G=k[z]+\sum_{x\in B}m_x\bigl([x]-[z]\bigr),
 \qquad m_x\in\mathbb Z.
\]
Therefore, $\gsum(\mathcal G)\in kz+\langle x-z:x\in B\rangle $.
Conversely, let
\[
 g\in kz+\langle x-z:x\in B\rangle .
\]
Then there exist integers $m_x$ such that
 $g=kz+\sum_{x\in B}m_x(x-z).$
Define
\[
 \mathcal G=k[z]+\sum_{x\in B}m_x\bigl([x]-[z]\bigr).
\]
This is a degree-$k$ divisor supported on $B$, and
\[
 \gsum(\mathcal G)
 =kz+\sum_{x\in B}m_x(x-z)=g.
\]
Thus every element of the coset is realized by such a divisor,
completing the proof.
\end{proof}

\section{Exact Maximal Lengths for $3\le k\le\Neven/2-3$}
\label{sec:middle}

In this section, we determine the exact values of
$\MEC(k,q)$ and $\MEC^*(k,q)$ for $q\ge47$ and
$3\le k\le\Neven/2-3$.
To this end, we first establish several results on
restricted sumsets in finite abelian groups.
Using these results, we derive upper bounds on the
lengths of MDS elliptic codes and characterize the
evaluation sets of codes attaining these bounds.
Finally, we construct MDS elliptic codes attaining
the corresponding upper bounds.

\subsection{Some Results on Restricted Sumsets}

In this subsection, we establish several results on the
covering properties of restricted sumsets in finite abelian
groups.
Let $G$ be a finite abelian group of order $N$, and write
$G[2]=\{x\in G:2x=0\}$.
We first establish a relation between the covering properties
of restricted $3$-sumsets and those of restricted $j$-sumsets.

\begin{lemma}\label{lem:reduction}
Let $A\subseteq G$ with $\abs A=n\ge14$ and $N\le2n+3$,
and let $W\subseteq A$ with $\abs W\le4$.
If $\Sigma_j(A)\ne G$ for some integer $j$ with
$3\le j\le n-3$, then there exists a subset $B$ of $A$
containing $W$ such that
\[
 \abs B\ge n-4,\qquad \Sigma_3(B)\ne G.
\]
\end{lemma}

\begin{proof}
By \eqref{eq:complement}, we may assume that
$j\le\lfloor n/2\rfloor$. Fix $g\notin\Sigma_j(A)$. Choose
$\beta\in G$ for which the number of unordered pairs of distinct
elements of $A$ with sum $\beta$ is maximal, and denote this number by
$l$. We call each such pair a $\beta$-pair. Any two distinct
$\beta$-pairs are disjoint. Indeed, if $\{x,y\}$ and $\{x,z\}$ satisfy
\[
 x+y=x+z=\beta,
\]
then $y=z$, so the two pairs coincide.
Averaging over the $N$ possible pair sums gives
\[
 l\ge \left\lceil \frac{\binom n2}{N}\right\rceil
 \ge\left\lfloor\frac n4\right\rfloor\ge3,
\]
where the first inequality follows from the integrality of $l$,
and the second follows from $N\le 2n+3$ and
$n(n-1)/(4n+6)>n/4-1$.

Define
\[
 t=\min\left\{l-3,\left\lfloor\frac{j-3}{2}\right\rfloor\right\},
 \qquad
 s=j-3-2t.
\]
Then we have $ s\ge0 $ and $ j=3+s+2t.$
If $t=\lfloor(j-3)/2\rfloor$, then $s\in\{0,1\}$. Otherwise,
$t=l-3$, and hence $s=j+3-2l$. Therefore,
\begin{equation}\label{eq:s}
    s\le\max\{1,j+3-2l\}.
\end{equation}
Since $j\le\lfloor n/2\rfloor$ and $l\ge\lfloor n/4\rfloor$, we get
\[
 j+3-2l
 \le\left\lfloor\frac n2\right\rfloor+3
 -2\left\lfloor\frac n4\right\rfloor
 \le4.
\]
Consequently, $0\le s\le4$.

Select $t+3$ of the $l$ disjoint $\beta$-pairs, and let $R\subseteq A$
be the union of these pairs. Choose
$S\subseteq A\setminus(R\cup W)$ with $\abs S=s$. Such a set $S$
exists since
\[
 \abs R+s+\abs W
 =2(t+3)+s+\abs W
 =j+3+\abs W
 \le j+7\le n.
\]
Now put
\[
 B=A\setminus S,\qquad h=g-\gsum(S)-t\beta.
\]
We now show that the set $B$ constructed above satisfies the required
condition $\Sigma_3(B)\ne G$. Otherwise, there
exist three distinct elements $x,y,z\in B$ such that $ h=x+y+z.$

These elements belong to at most three of the selected $\beta$-pairs in $R$,
so at least $t$ selected $\beta$-pairs remain disjoint from $\{x,y,z\}$.
Adjoining $t$ such pairs and the elements of $S$ gives $3+2t+s=j$
distinct elements of $A$. Their sum is
\[
 x+y+z+t\beta+\gsum(S)
 =h+t\beta+\gsum(S)=g,
\]
contradicting $g\notin\Sigma_j(A)$. Therefore,
$ h\notin\Sigma_3(B).$
Moreover, $\abs S=s\le4$ and $S\cap W=\varnothing$ imply that
\[
 \abs B=n-s\ge n-4,\qquad W\subseteq B.
\]
The use of disjoint equal-sum pairs also occurs in
\cite[Proposition~26]{CH}.
\end{proof}
The following strengthening of Lemma~\ref{lem:reduction} holds when
$n\ge30$.
\begin{corollary}\label{cor:reduction}
Under the hypotheses of Lemma~\ref{lem:reduction}, suppose further
that $n\ge30$. Then there is a set $W\subseteq B\subseteq A$ such that
\[
 \abs B=n-1,\qquad \Sigma_3(B)\ne G.
\]
\end{corollary}

\begin{proof}
Retain the notation $g,\beta,l,t,s,S,B,h$ from the proof of
Lemma~\ref{lem:reduction}. Thus
\[
 W\subseteq B\subseteq A,\qquad
 \abs B=n-s,\qquad h\notin\Sigma_3(B).
\]
It suffices to prove that $s\le1$.

Choose $B_0\subseteq B$ with $\abs{B_0}=n-4$. In particular,
$h\notin\Sigma_3(B_0)$. For each $x\in B_0$, every pair $\{u,v\}$ of
distinct elements of $B_0$ satisfying $u+v=h-x$
must contain $x$. Otherwise, $h\in\Sigma_3(B_0)$. Moreover, there is at most one such pair
containing $x$, since the other element must be $h-2x$.

Consequently, at least $\binom{n-4}{2}-(n-4)$ pairs of distinct elements of $B_0$ have sums in $ G\setminus\{h-x:x\in B_0\}.$
This set $G\setminus\{h-x:x\in B_0\}$ has at most $N-(n-4)$ elements. By the maximality of $l$,
\[
l\ge\frac{\binom{n-4}{2}-(n-4)}{N-n+4}
=\frac{(n-4)(n-7)}{2(N-n+4)}
\ge\frac{(n-4)(n-7)}{2(n+7)}>\frac{n+2}{4},
\]
where $N\le2n+3$ was used in the penultimate inequality. The final
strict inequality is equivalent to
\[
 (n-30)(n-1)+12>0,
\]
which holds since $n\ge30$.
It follows that $2l>\frac{n+2}{2}$.
Combining this with $j\le\lfloor n/2\rfloor$ gives $j+3-2l\le1.$
By \eqref{eq:s}, we obtain $s\le1$.

If $s=1$, then $\abs B=n-1$, and $B$ already has the required
properties. If $s=0$, delete from $B$ any single element outside $W$.
The resulting set $B'$ contains $W$, has exactly $n-1$ elements, and still
satisfies $h \notin \Sigma_3(B')$. This completes the proof.
\end{proof}

The following lemma plays a key role in proving the main
results of this section.

\begin{lemma}\label{lem:inverse}
Let $G$ be a finite abelian group of order $N$, and let
$B\subseteq G$ with $\abs B=b$. Put $c=\abs{G[2]}+2$,
and suppose that
\[
 b>\max\left\{4c,\frac{2N+4c}{5}\right\}.
\]
If $\Sigma_3(B)\ne G$, then $B$ is contained in a coset
of a subgroup of $G$ of index two. Equivalently, if $B$
is not contained in any coset of a subgroup of $G$ of
index two, then $\Sigma_3(B)=G$.
\end{lemma}

\begin{proof}
Assume that $\Sigma_3(B)\ne G$. Fix $h\notin\Sigma_3(B)$.  For each $a\in B$, we first show that
\begin{equation}\label{eq:a+B inter h-B less than c}
     \abs{(a+B)\cap(h-B)}\le c.
\end{equation}
Indeed, an element of this intersection corresponds to $x,y\in B$
satisfying
\[
 a+x=h-y.
\]
Or equivalently, $a+x+y=h$.
Since $h\notin\Sigma_3(B)$, the elements $a,x,y$ cannot be pairwise
distinct. Thus $x=a$, $y=a$, or $x=y$. Each of the first two cases
contributes at most one element. In the third case, $2x=h-a$, 
which has at most $\abs{G[2]}$ solutions. Therefore,
\[
 \abs{(a+B)\cap(h-B)}\le\abs{G[2]}+2=c.
\]
For any $X\subseteq G$ and $d\in G$, define
\[
 r_X(d)=\abs{X\cap(X+d)}.
\]
Let $d=a-a'\in B-B$ with $a,a'\in B$. Then
\[
 r_B(d)=\abs{B\cap(B+d)}=\abs{(a+B)\cap(a'+B)}.
\]
By \eqref{eq:a+B inter h-B less than c}, we have
\[
  \abs{(a+B)\cap(h-B)}\le c, \qquad   \abs{(a'+B)\cap(h-B)}\le c.
\]
Therefore, we get 
\[
\abs{(a+B)\setminus(h-B)}\ge b-c, \qquad   \abs{(a'+B)\setminus(h-B)}\ge b- c.
\]
Set $U_a=(a+B)\setminus(h-B)$ and $U_{a'}=(a'+B)\setminus(h-B)$.
Since
$\abs{G\setminus(h-B)}=N-b$ and $U_a \cup U_{a'} \subseteq G \setminus (h-B)$, we have
\begin{equation}\label{eq:r_B(d)>b/2}
\begin{aligned}
 r_B(d)
 &=\abs{(a+B)\cap(a'+B)}\\
 &\ge\abs{((a+B)\cap(a'+B))\setminus(h-B)}\\
 &=\abs{U_a}+\abs{U_{a'}}-\abs{U_a\cup U_{a'}}\\
 &\ge2(b-c)-(N-b)\\
 &=3b-N-2c>\frac b2,
\end{aligned}
\end{equation}
where the last inequality follows from $5b>2N+4c$.

Next, we show that $H:=B-B$ is a subgroup of $G$. Indeed, $0\in H$ and
$H=-H$. By \eqref{eq:r_B(d)>b/2}, for any $h_1,h_2\in H$, both
$ B\cap(B+h_1)$ and $ B\cap(B+h_2)$
are subsets of $B$ with more than $b/2$ elements, so they have a common
element $z$. Then $z-h_1,z-h_2\in B$, and hence
\[
 h_1-h_2=(z-h_2)-(z-h_1)\in B-B=H.
\]
Thus $H$ is closed under subtraction, proving that $H$ is a subgroup of $G$.

We now prove that $H$ is a proper subgroup of $G$. Put $C=G\setminus B$.
For every $d\in H$, we have
\[
 r_C(d)=\abs{G\setminus (B \cup(B+d))} =N-2b+r_B(d)\ge b-2c>\frac b2,
\]
where the first inequality uses $r_B(d)\ge3b-N-2c$ and the last
inequality follows from $b>4c$. Let $\mathbf 1_B$ denote the indicator function of $B$. Then $r_B(d)=\abs{B\cap(B+d)}
 =\sum_{x\in G}\mathbf 1_B(x)\mathbf 1_B(x-d).$
If $H=G$, summing the lower
bounds for $r_B(d)$ and $r_C(d)$ over all $d\in G$ would give
\[
 \sum_{d\in G}r_B(d)=\sum_{d\in G}\sum_{x\in G}\mathbf 1_B(x)\mathbf 1_B(x-d)=b^2>\frac{Nb}{2}
\]
and
\[
 \sum_{d\in G}r_C(d)=(N-b)^2>\frac{Nb}{2}.
\]
Consequently, we have $ \min\{b,N-b\}^2>\frac{Nb}{2}.$ This is impossible, since
$\min\{b,N-b\}\le b$ and 
$\min\{b,N-b\}\le\frac N2$
imply
$ \min\{b,N-b\}^2\le\frac{Nb}{2}.$
Therefore, $H$ is a proper subgroup of $G$.

Finally, we show that $H$ is an index-two subgroup of $G$. Fix $b_0\in B$. Since $B-B=H$, we have $B\subseteq b_0+H$.
Therefore
\[
 \abs H\ge b>\frac{2N}{5}>\frac N3.
\]
Since $H$ is a proper subgroup of $G$, this forces $[G:H]=2$. Thus $B$ is contained in
the coset $b_0+H$ of an index-two subgroup, as required. This completes the proof.
\end{proof}

\subsection{Upper Bounds on the Length of MDS Elliptic Codes}
Combining the results of the preceding subsection with
Lemma~\ref{lem:criterion}, we obtain an upper bound on
the length of MDS elliptic codes and characterize the
evaluation sets of codes attaining equality $n=\Neven/2$ in Proposition~\ref{prop:equality}.

\begin{proposition}\label{prop:equality}
Let $q\ge47$ and let $C(E,\mathcal D,\mathcal G)$ be an $[n,k]$ MDS elliptic code
with $3\le k\le n-3$. Then $n\le\Neven/2$. If equality holds, then
$\abs{E(\Fq)}=\Neven$ and $\mathcal D$ is a coset of an index-two subgroup of $E(\Fq)$.
\end{proposition}

\begin{proof}
Write $N=\abs{E(\Fq)}$. If $n<\Neven/2$, the asserted upper bound is
immediate. Therefore we only need to show that the remaining assumption
$ n\ge\frac{\Neven}{2}$
forces $n=\Neven/2$, and that equality implies the stated conditions for equality.
Since the code is MDS, Lemma~\ref{lem:criterion} gives
 $\gsum(\mathcal G)\notin\Sigma_k(\mathcal D).$
In particular, $ \Sigma_k(\mathcal D)\ne E(\Fq).$

We first verify the numerical hypotheses needed in
Corollary~\ref{cor:reduction}. Lemma~\ref{lem:orders} gives
$N\le\Neven+3$, while Table~\ref{tab:orders} gives $\Neven\ge60$.
Since $n\ge\Neven/2$, it follows that
\[
 n\ge30,\qquad N\le\Neven+3\le2n+3.
\]

Suppose, for contradiction, that $\mathcal D$ is contained in no coset
of an index-two subgroup. Choose $a_0\in\mathcal D$. For each
index-two subgroup $H\le E(\Fq)$, we have
$\mathcal D\nsubseteq a_0+H$, so we may choose
\[
 a_H\in\mathcal D\setminus(a_0+H).
\]
Define
\[
 W=\{a_0\}\cup
 \{a_H:H\le E(\Fq),\ [E(\Fq):H]=2\}.
\]
By Lemma~\ref{lemma:order_two} and
Lemma~\ref{lem:groupstructure}, the number of index-two subgroups of
$E(\Fq)$ is $\abs{E(\Fq)[2]}-1\le3.$
Consequently, $\abs W\le4$.
For every index-two subgroup $H$, the points $a_0$ and $a_H$ belong to
different $H$-cosets. Therefore, no
subset of $\mathcal D$ containing $W$ can be contained in an
index-two coset.

Since $3\le k\le n-3$, Corollary~\ref{cor:reduction} applies to
$A=\mathcal D$. It yields a set $B$ such that
\[
 W\subseteq B\subseteq\mathcal D,\qquad
 \abs B=n-1,\qquad \Sigma_3(B)\ne E(\Fq).
\]
Put $ c=\abs{E(\Fq)[2]}+2.$
Lemma~\ref{lem:groupstructure} gives $c\le6$, so $n\ge30$ implies
\[
 \abs B=n-1>4c.
\]
We also claim that
\[
 2N+4c\le4n+24<5(n-1).
\]
Indeed, if $N$ is even, then the definition of $\Neven$ gives
$N\le\Neven\le2n$, and $c\le6$. If $N$ is odd, then
$E(\Fq)[2]=\{O\}$, so $c=3$, and $N\le2n+3$. These estimates prove
the first inequality. The second inequality is equivalent to $n>29$.

Thus Lemma~\ref{lem:inverse} applies to $B$ and shows that $B$ is
contained in a coset of an index-two subgroup. This contradicts the
construction of $W$, since $W\subseteq B$.

Therefore, $\mathcal D\subseteq u+H$ for some $u\in E(\Fq)$ and some
subgroup $H\le E(\Fq)$ of index two. In particular, $N$ is even, so the definition
of $\Neven$ gives $N\le\Neven$. It follows that
\[
 \frac{\Neven}{2}
 \le n
 \le\abs{u+H}
 =\abs H
 =\frac N2
 \le\frac{\Neven}{2}.
\]
Equality must hold throughout. Hence
\[
 N=\Neven,\qquad n=\frac{\Neven}{2},
\]
and $\abs{\mathcal D}=\abs{u+H}$. Since
$\mathcal D\subseteq u+H$, we conclude that $\mathcal D=u+H$. This
proves both the upper bound and the characterization of the evaluation sets.
\end{proof}

The argument of Proposition~\ref{prop:equality}
also yields a length bound for MDS elliptic codes
on a fixed elliptic curve.

\begin{theorem}\label{thm:fixed-curve}
Let $E$ be an elliptic curve over $\Fq$ with
$N=\abs{E(\Fq)}\ge60$.
Let $C(E,\mathcal D,\mathcal G)$ be an $[n,k]$
MDS elliptic code with $3\le k\le n-3$.
Then $n\le N/2$, with equality only if
$\mathcal D$ is a coset of an index-two subgroup
of $E(\Fq)$.
In particular, for $q\ge77$, these conclusions
hold for every elliptic curve over $\Fq$.
\end{theorem}

\begin{proof}
Write $G=E(\Fq)$ and $c=\abs{G[2]}+2$.
Suppose that $n\ge N/2$. Then $n\ge30$, $N\le2n$,
and $c\le6$. Thus
\[
 n-1>4c,\qquad 2N+4c\le4n+24<5(n-1).
\]
Suppose that $\mathcal D$ is contained in no coset
of an index-two subgroup of $G$.
As in the proof of Proposition~\ref{prop:equality},
there exists a subset $W\subseteq\mathcal D$
with $\abs W\le4$ that is contained in no such coset.
By Lemma~\ref{lem:criterion}, we have
$\Sigma_k(\mathcal D)\ne G$.
Corollary~\ref{cor:reduction} yields a set
$W\subseteq B\subseteq\mathcal D$ with
$\abs B=n-1$ and $\Sigma_3(B)\ne G$.
By Lemma~\ref{lem:inverse}, $B$ is contained in a
coset of an index-two subgroup of $G$, contrary
to the choice of $W$.

Hence $\mathcal D$ is contained in a coset of
an index-two subgroup of $G$.
Since every such coset has $N/2$ elements and
$n\ge N/2$, we obtain $n=N/2$, and $\mathcal D$
equals the coset.

Finally, for $q\ge77$, the Hasse--Weil bound \eqref{eq:Hasse} gives
\[
 N\ge(\sqrt q-1)^2
 \ge(\sqrt{77}-1)^2>60.
\]
This completes the proof.
\end{proof}

\subsection{Exact Maximal Lengths and Constructions}

In this subsection, we establish the exact values of
$\MEC(k,q)$ and $\MEC^*(k,q)$ by constructing MDS elliptic
codes attaining the corresponding upper bounds.
To determine $\MEC^*(k,q)$, we first establish the following
result on restricted sumsets of cosets of subgroups of
$E(\Fq)$.

\begin{lemma}\label{lem:coset}
Let $H\le G=E(\Fq)$ with $\abs H\ge5$, and let $v\in G$. For
$1\le j<\abs H$,
\[
\Sigma_j(v+H)=jv+H.
\]
\end{lemma}

\begin{proof}
Every $j$-element subset of $v+H$ can be written as
$\{v+x_1,\ldots,v+x_j\}$ with distinct $x_1,\ldots,x_j\in H$. Its sum
is $jv+x_1+\cdots+x_j$, and hence $ \Sigma_j(v+H)=jv+\Sigma_j(H).$
It therefore suffices to prove that $\Sigma_j(H)=H$.
By \eqref{eq:complement}, we may assume $j\le\abs H/2$.
Lemma~\ref{lem:groupstructure} gives
\[
 \abs{H[2]}\le\abs{E(\Fq)[2]}\le4<\abs H.
\]
Thus $H[2]$ is a proper subgroup of $H$, and therefore
$\abs{H[2]}\le\abs H/2$. The elements of $H\setminus H[2]$ form
$ (\abs H-\abs{H[2]}) / 2$
disjoint pairs $\{x,-x\}$ with $x\ne-x$. Since
$j\le\abs H/2$, we see that at least $\lceil j/2\rceil$ such pairs are
available. Each pair consists of two distinct elements and has sum $O$.

We first show that $O\in\Sigma_j(H)$. If $j=2r$, choose $r$ of these
pairs. If $j=2r+1$, choose $r$ pairs together with the element $O$.
In either case, the chosen set consists of $j$ distinct elements whose
sum is $O$.

Now let $g\in H\setminus\{O\}$. Define
\[
 T=
 \begin{cases}
 \{g\},&j\text{ odd},\\
 \{g,O\},&j\text{ even}.
 \end{cases}
\]
The elements of $T$ are distinct and their sum is $g$. To obtain a
$j$-element subset, it remains to adjoin $\lceil j/2\rceil-1$ disjoint
inverse pairs.

At most one available pair meets $T$. Indeed, $O$ belongs to no such
pair, and the only possible pair containing $g$ is $\{g,-g\}$; if
$g=-g$, then $g$ also belongs to no such pair. Discarding this pair if
necessary leaves at least $\lceil j/2\rceil-1$ pairs. Adjoining the
required number of them to $T$ gives $j$ distinct elements of $H$
whose sum is $g$. Hence $g\in\Sigma_j(H)$.
This proves $\Sigma_j(H)=H$, and consequently $ \Sigma_j(v+H)=jv+H.$

\end{proof}

For the construction of MDS elliptic codes of even dimension,
we also need the existence of a place of degree three whose
group sum is $O$.

\begin{lemma}[{\cite{CHHZ}}]
\label{lem:degthree}
Let $q\ge6$ be a prime power, and let $E$ be an elliptic curve over
$\Fq$. Then there exists a place $R$ of degree three on $E$ such that
$\gsum([R])=O$.
\end{lemma}

We now prove the exact formulas for the case $3\le k\le\Neven/2-3$ and construct
codes attaining them.

\begin{theorem}\label{thm:middle}
Let $q\ge47$ and $3\le k\le\Neven/2-3$. Then
\[
 \MEC(k,q)=\frac{\Neven}{2},\qquad
 \MEC^*(k,q)=
 \begin{cases}
    \Neven/2,& k\text{ odd},\\
    \Neven/2-1,& k\text{ even}.
 \end{cases}
\]
\end{theorem}
\begin{proof}

We first establish the upper bounds. Suppose that an MDS code of
length $n\ge\Neven/2$ exists. Since $n-k\ge3$,
Proposition~\ref{prop:equality} gives $n=\Neven/2$ and
$\mathcal D=u+H$ for some $u\in E(\Fq)$ and some subgroup $H\subseteq E(\Fq)$ of index two.
Therefore, \[
\MEC(k,q) \le \frac{\Neven}{2} ,\qquad \MEC^*(k,q) \le \frac{\Neven}{2}.
\]
Table~\ref{tab:orders} gives $\abs H=\Neven/2\ge30$.
Now assume that $k$ is even and $\Supp(\mathcal G)\subseteq E(\Fq)$. Since
$\Supp(\mathcal G)$ is disjoint from $\mathcal D$, every point in it lies in the
 complement of $u+H$, and hence $\gsum(\mathcal G)\in H$. On the other hand,
Lemma~\ref{lem:coset} gives
\[
\Sigma_k(\mathcal D)=\Sigma_k(u+H)=ku+H=H
\]
since $k$ is even. Thus $\gsum(\mathcal G)\in\Sigma_k(\mathcal D)$, contrary
to Lemma~\ref{lem:criterion}. Under the restriction that the support of $\mathcal G$ consists entirely
of $\Fq$-rational points, the maximal length is therefore at most
$\Neven/2-1$ for even dimensions.

To attain these bounds, we choose an elliptic curve $E/\Fq$ with
$\abs{E(\Fq)}=\Neven$; since its order is even, $E(\Fq)$ then has a
subgroup $H$ of index two. We fix $u\in E(\Fq)\setminus H$, and we
consider three cases according to the parity of $k$ and, for even $k$,
to the support of $\mathcal G$.

\medskip
\noindent\emph{Case 1: $k$ odd.}
We take $\mathcal D=u+H$ and $\mathcal G=k[O]$.
Lemma~\ref{lem:coset} gives
$\Sigma_k(\mathcal D)=ku+H=u+H$, whereas $\gsum(\mathcal G)=O$ lies in $H$.
Thus $C(E,\mathcal D,\mathcal G)$ is an MDS code of length $\Neven/2$, and its
defining divisor $\mathcal G$ is supported on a rational point. 

\medskip
\noindent\emph{Case 2: $k$ even, with no restriction imposed on $\mathcal G$.}
We take $\mathcal D=H$. By
Lemma~\ref{lem:degthree}, there is a place $R$ of degree three on $E$
with $\gsum([R])=O$, and we put $\mathcal G=[R]+(k-3)[u]$. This divisor has
degree $k$ and support disjoint from $\mathcal D$.
Since $k-3$ is odd,
\[
\gsum(\mathcal G)=(k-3)u\in u+H,
\]
whereas $\Sigma_k(\mathcal D)=H$. Lemma~\ref{lem:criterion} therefore
gives $\MEC(k,q)=\Neven/2$.

\medskip
\noindent\emph{Case 3: $k$ even, with the support of $\mathcal G$ consisting
entirely of $\Fq$-rational points.}
We take instead
\begin{equation}\label{eq:evencase}
       \mathcal D=(u+H)\setminus\{u\},\qquad \mathcal G=(k+1)[O]-[u].
\end{equation}
By Lemma~\ref{lem:criterion}, the code $C(E, \mathcal{D}, \mathcal G)$ is MDS if and only if 
$\gsum{((k+1)[O]-[u])} \notin \Sigma_k((u+H)\setminus\{u\}).$
Assume, for contradiction, that this condition fails. There exist distinct points $p_1, \dots, p_k \in \mathcal{D}$ such that
\[
\gsum\bigl((k+1)[O] - [u]\bigr) = p_1 + \cdots + p_k.\]
Since $k$ is even, we have
$p_1+\cdots+p_k+u\in u+H$, whereas
$\gsum((k+1)[O])=O\in H$, a contradiction.
Thus, we get $\MEC^*(k,q)=\Neven/2-1$. This completes the proof.

\end{proof}
\begin{remark}
The construction in Case~1 is based on that of Han and
Ren~\cite{HR23}, while the constructions in Cases~2 and~3
are based on those of Chen et al.~\cite{CHHZ}.
Theorem~\ref{thm:middle} extends the range of field orders
and dimensions for which these constructions attain the
exact maximal lengths of MDS elliptic codes.
\end{remark}
\section{Exact Maximal Lengths for the Remaining Dimensions}
\label{sec:end}

In this section, we determine the exact values of
$\MEC(k,q)$ and $\MEC^*(k,q)$ for $q\ge47$ and
the dimensions not covered by Theorem~\ref{thm:middle}.
To this end, we first determine the maximal length of
MDS elliptic codes of dimension two on a fixed elliptic
curve and then establish the exact values of
$\MEC(2,q)$ and $\MEC^*(2,q)$.
We next determine the maximal lengths for
$k\ge\Neven/2-2$.
Combining these results with Theorem~\ref{thm:middle},
we complete the proof of Theorem~\ref{thm:main}.

\subsection{MDS Elliptic Codes on a Fixed Elliptic Curve}

The following proposition determines the maximal length
of MDS elliptic codes of dimension two on a fixed
elliptic curve.

\begin{proposition}\label{prop:two}
Let $E/\Fq$ be an elliptic curve with
$N=\abs{E(\Fq)}\ge9$. For $k=2$, the maximal length of an MDS
elliptic code $C(E,\mathcal D,\mathcal G)$ on $E$ is
\[
 \frac{N+\abs{E(\Fq)[2]}}{2}
\]
both without any restriction on $\mathcal G$ and under the restriction $\Supp(\mathcal G)\subseteq E(\Fq)$.
\end{proposition}

\begin{proof}
Write $\tau=\abs{E(\Fq)[2]}$. We first establish the upper bound and
then construct an evaluation set attaining it.

By the critical-number formula of Bajnok~\cite{Bajnok},
every subset $A\subseteq E(\Fq)$ with
$\Sigma_2(A)\ne E(\Fq)$ satisfies
\[
 \abs A\le\frac{N+\tau}{2}.
\]
For $k=2$, this gives
\[
 n\le\frac{N+\tau}{2},
\]
as also established by Han and Ren~\cite{HR24}.


To prove that this bound is attained, it
suffices to consider the restricted case in which
$\Supp(\mathcal G)$ consists entirely of $\Fq$-rational points, since
this also establishes attainability when no restriction is imposed on
$\mathcal G$.

We first construct a suitable evaluation set. Let $\mathcal D_0$ contain
every point of $E(\Fq)[2]$ and exactly one representative from each of
the remaining inverse pairs $\{x,-x\}$. Then
\[
 \abs{\mathcal D_0}=\frac{N+\tau}{2}.
\]
Moreover, $O\notin\Sigma_2(\mathcal D_0)$. Indeed, two distinct points
$x,y\in\mathcal D_0$ satisfy $x+y=O$ only if they form an inverse pair
with $x\ne-x$, whereas $\mathcal D_0$ contains exactly one point from
each such pair.

Put $B=E(\Fq)\setminus\mathcal D_0$. We claim that the representatives
in the preceding construction can be chosen so that
\[
 \langle B-B\rangle=E(\Fq).
\]
To prove this, we distinguish two cases.

Suppose first that $N>3\tau$. Then
\[
 \abs B=\frac{N-\tau}{2}>\frac N3.
\]

Assume, for contradiction, that $H:=\langle B-B\rangle$ is a proper
subgroup of $E(\Fq)$. Fix $b_0\in B$. For every $b\in B$, we have
$b-b_0\in H$, so $B\subseteq b_0+H$. Since $\abs B>N/3$, this subgroup $H$ must have index
two.

The two cosets of $H$ are $b_0+H$ and its complement
$E(\Fq)\setminus(b_0+H)$. Since $B\subseteq b_0+H$ and
$\mathcal D_0=E(\Fq)\setminus B$, we obtain
\[
 E(\Fq)\setminus(b_0+H)\subseteq\mathcal D_0.
\]
Since $H$ has index two, every element of the quotient group
$E(\Fq)/H$ is its own inverse. Thus, if
$x\in E(\Fq)\setminus(b_0+H)$, then $-x$ also belongs to
$E(\Fq)\setminus(b_0+H)$. Moreover, this coset has $N/2>\tau$
elements. Since $E(\Fq)$ has only $\tau$ points satisfying
$x=-x$, the coset must contain a pair $\{x,-x\}$ with $x\ne-x$. Thus
$\mathcal D_0$ contains such a pair,
contrary to its construction. Hence
$\langle B-B\rangle=E(\Fq)$.

Now suppose that $N\le3\tau$. By
Lemmas~\ref{lem:groupstructure} and \ref{lem:cyclicstructure}, $\tau\le4$ and $E(\Fq)$ has at most two
cyclic factors. Since $N\ge9$ and $N\le3\tau$, we have $\tau\ge3$. As $E(\Fq)$ has at
most two cyclic factors, $\tau\in\{1,2,4\}$, and therefore $\tau=4$.
It follows that $N\le12$. Moreover, $4=\abs{E(\Fq)[2]}$ divides $N$ by
Lagrange's theorem. Together with $N\ge9$, this forces
\[
 (N,\tau)=(12,4).
\]
Thus we may write
\[
 E(\Fq)=\langle P\rangle\oplus\langle Q\rangle
 \simeq\mathbb Z/6\mathbb Z\oplus\mathbb Z/2\mathbb Z.
\]
We have
\[
 -P=5P,\qquad -2P=4P,\qquad -(P+Q)=5P+Q.
\]
Thus $P$, $2P$, and $P+Q$ belong, respectively, to the pairwise
disjoint two-element sets
\[
 \{P,-P\},\qquad \{2P,-2P\},\qquad \{P+Q,-(P+Q)\},
\]
each of which contains a point together with its inverse. Choose these three points as the representatives placed
in $B$. Their differences generate both $P$ and $Q$, and therefore
$\langle B-B\rangle=E(\Fq)$. This proves the claim in all cases.

Finally, since $\langle B-B\rangle=E(\Fq)$,
Lemma~\ref{lem:divisorsums} allows us to choose a divisor $\mathcal G$
such that
\[
 \deg\mathcal G=2,\qquad
 \gsum(\mathcal G)=O,\qquad
 \Supp(\mathcal G)\subseteq B.
\]
In particular, $\Supp(\mathcal G)$ consists entirely of $\Fq$-rational
points and is disjoint from $\mathcal D_0$. Since
$O\notin\Sigma_2(\mathcal D_0)$, Lemma~\ref{lem:criterion} shows that
$C(E,\mathcal D_0,\mathcal G)$ is MDS. Its length is
$(N+\tau)/2$, so the upper bound is attained in the restricted case,
and hence also when no restriction is imposed on $\mathcal G$.
\end{proof}


The construction in Proposition~\ref{prop:two} also enables
us to construct MDS elliptic codes of length $k+2$ and
dimension $k$, as shown in the following proposition.

\begin{proposition}\label{prop:codimtwo}
Let $E/\Fq$ be an elliptic curve with
$N=\abs{E(\Fq)}\ge9$. For every integer $k$ satisfying
\[
 2\le k\le\frac{N+\abs{E(\Fq)[2]}}{2}-2,
\]
there exists an MDS elliptic code
$C(E,\mathcal D,\mathcal G)$ of length $k+2$ and
dimension $k$ with $\Supp(\mathcal G)\subseteq E(\Fq)$.
\end{proposition}
\begin{proof}
Let $\mathcal D_0$ and
$B=E(\Fq)\setminus\mathcal D_0$
be as in the proof of Proposition~\ref{prop:two}. For $k$ in the asserted range, choose any
$\mathcal D\subseteq\mathcal D_0$ of size $k+2$. The property
$O\notin\Sigma_2(\mathcal D)$ is inherited from $\mathcal D_0$, so
\eqref{eq:complement} gives
$\gsum(\mathcal D)\notin\Sigma_k(\mathcal D)$.
Lemma~\ref{lem:divisorsums} realizes a divisor $\mathcal G$ of degree $k$ with
$\gsum(\mathcal G)=\gsum(\mathcal D)$ and support on $B$. This support consists entirely of $\Fq$-rational points and is disjoint
from $\mathcal D$. Lemma~\ref{lem:criterion}
therefore gives the required MDS code.
\end{proof}

\subsection{Exact Values of $\MEC(2,q)$ and $\MEC^*(2,q)$}

By Proposition~\ref{prop:two}, determining the exact values
of $\MEC(2,q)$ and $\MEC^*(2,q)$ amounts to maximizing
$(N+\abs{E(\Fq)[2]})/2$ over all elliptic curves over $\Fq$.
To this end, we first investigate whether, for a realizable
number $N$ of $\Fq$-rational points with $4\mid N$, there
exists an elliptic curve $E/\Fq$ with
$\abs{E(\Fq)}=N$ and $\abs{E(\Fq)[2]}=4$.
\begin{lemma}\label{lem:fulltwo}
Let $q$ be an odd prime power, and let $E/\Fq$ be an
elliptic curve with $4\mid\abs{E(\Fq)}$. Then there
exists an elliptic curve $E'/\Fq$ such that
\[
 \abs{E'(\Fq)}=\abs{E(\Fq)}
 \qquad\text{and}\qquad
 \abs{E'(\Fq)[2]}=4.
\]
\end{lemma}

\begin{proof}

If $\abs{E(\Fq)[2]}=4$, there is nothing to
prove. We may therefore suppose that $E$ has a unique nonzero $\Fq$-rational
point $R$ of order two. A finite abelian group with a unique element of order two
has cyclic Sylow $2$-subgroups; the Sylow $2$-subgroup of $E(\Fq)$ is
therefore cyclic, and by assumption its order is divisible by four.
Such a group contains a rational point $S$ of order four, and $2S$ is
its unique element of order two, namely $R$.

Consider the  isogeny $\phi:E\to E'=E/\langle R\rangle$,
which is defined over $\Fq$. The curves $E$ and $E'$ have the same
number of rational points~\cite[Ch.~V]{Silverman}, so it remains to
show that $\abs{E'(\Fq)[2]}=4$.

Since $\ker\phi=\langle R\rangle\subseteq E[2]$ and $\abs{E[2]}=4$,
the image $\phi(E[2])$ has order two. Moreover, $E[2]$ is stable under
the Frobenius endomorphism $\pi_q$, and $\phi$ commutes with $\pi_q$
since it is defined over $\Fq$. Hence $\phi(E[2])$ is also stable
under $\pi_q$. Writing $\phi(E[2])=\{O,Q\}$, we see that $\pi_q$ fixes
$O$ and therefore must also fix $Q$. Thus $Q$ is $\Fq$-rational. Since $2S=R$ and
$R\in\ker\phi$, we have
\[
 2\phi(S)=\phi(2S)=\phi(R)=O.
\]
Moreover, $\phi(S)\ne O$; otherwise $S$ would belong to
$\ker\phi=\{O,R\}$, contradicting the fact that $S$ has order four.
Thus $\phi(S)$ is a nonzero $\Fq$-rational point of order two.

We now show that $\phi(S)$ is distinct from the nonzero
$\Fq$-rational point $Q\in\phi(E[2])$ obtained above. Write
$Q=\phi(T)$ for some $T\in E[2]$, and suppose, for contradiction,
that $\phi(S)=Q$. Then $\phi(S)=\phi(T)$, so
\[
 S-T\in\ker\phi=\langle R\rangle.
\]
Since every element of $\langle R\rangle$ has order dividing two, it
follows that $2S=2T$. But $T\in E[2]$, and hence $2S=2T=O$,
contradicting $2S=R\ne O$. Therefore, $\phi(S)\ne Q$.

Thus $E'$ has two distinct nonzero rational points of order two.
Together with $O$ and their sum, these give all four points of
$E'[2]$, and all of them are $\Fq$-rational. Thus, we get $\abs{E'(\Fq)[2]}=4.$ This completes the proof.

\end{proof}

Combining Proposition~\ref{prop:two} with
Lemmas~\ref{lem:orders} and~\ref{lem:fulltwo},
we are now in a position to determine the exact values
of $\MEC(2,q)$ and $\MEC^*(2,q)$.

\begin{proof}[Proof of \eqref{eq:dimtwo}]
We consider the case of dimension two. Since $q\ge47$, the Hasse--Weil bound ensures that
$N\ge9$ for every elliptic curve $E$ over $\Fq$.
For each elliptic curve $E/\Fq$, write
\[
 N=\abs{E(\Fq)},\qquad \tau=\abs{E(\Fq)[2]}.
\]
By Proposition~\ref{prop:two}, its
maximal length is exactly $(N+\tau)/2$, and the bound is attained with
a defining divisor $\mathcal G$ satisfying
$\Supp(\mathcal G)\subseteq E(\Fq)$. It therefore remains to maximize
$(N+\tau)/2$ over all elliptic curves $E$ over $\Fq$.

Suppose first that $N$ is even. Then $\tau\in\{2,4\}$, and the
definition of $\Neven$ gives $N\le\Neven$. Consequently,
\[
 \frac{N+\tau}{2}\le\frac{\Neven}{2}+2.
\]
Moreover, a curve with $N=\Neven$ has $\tau\ge2$ and therefore gives
length at least $\Neven/2+1$. For an even-order curve, the larger value
$\Neven/2+2$ is attained precisely when
\[
 N=\Neven\qquad\text{and}\qquad \tau=4.
\]
These conditions require $q$ to be odd, since $\tau\le2$ in
characteristic two, and require $4\mid\Neven$, since
$\abs{E(\Fq)[2]}=4$ divides $N=\Neven$. Conversely, if $q$ is odd and
$4\mid\Neven$, Lemma~\ref{lem:fulltwo} provides a curve with
$N=\Neven$ and $\tau=4$. Thus even-order curves attain
$\Neven/2+2$ exactly under these two conditions, and otherwise attain
at most $\Neven/2+1$.

Now suppose that $N$ is odd. Then $\tau=1$, so the maximal length on
the curve is $(N+1)/2$. Lemma~\ref{lem:orders} gives
$N\le\Neven+3$, and hence
\[
 \frac{N+1}{2}\le\frac{\Neven}{2}+2.
\]
Equality holds precisely when $N=\Neven+3$. By
Lemma~\ref{lem:orders}, a curve of this order exists exactly in Case
(O1) of Table~\ref{tab:orders}, and in that case its order is odd. In the other three cases,
every odd order satisfies $N\le\Neven+1$, so the corresponding length
is at most $\Neven/2+1$.

Therefore, maximizing over all elliptic curves $E$ over $\Fq$ gives
\[
 \MEC(2,q)=\MEC^*(2,q)=
 \begin{cases}
  \Neven/2+2,
  &\text{in Case (O1), or if $q$ is odd and $4\mid\Neven$},\\[2pt]
  \Neven/2+1,&\text{otherwise},
 \end{cases}
\]
which proves~\eqref{eq:dimtwo}.
\end{proof}

\subsection{Completion of the Proof of Theorem~\ref{thm:main}}

Having determined the exact values of $\MEC(2,q)$ and
$\MEC^*(2,q)$, we now determine the maximal lengths for
$k\ge\Neven/2-2$.
We also determine all possible lengths and dimensions
of nontrivial MDS elliptic codes over $\Fq$, thereby
completing the proof of Theorem~\ref{thm:main}.

\begin{proof}[Proof of Theorem~\ref{thm:main}]
Theorem~\ref{thm:middle} establishes the first two rows of
Table~\ref{tab:main}. It remains to determine $\MEC(k,q)$
and $\MEC^*(k,q)$ for $k\ge\Neven/2-2$.

Suppose that there exists a nontrivial MDS elliptic code
of length $n$ and dimension $k$ with $k\ge\Neven/2-2$.
If $n\ge k+3$, then $3\le k\le n-3$ and
$n\ge\Neven/2+1$, contradicting
Proposition~\ref{prop:equality}.
Therefore, we must have $n=k+2$.

Let $C(E,\mathcal D,\mathcal G)$ be an MDS elliptic code
of length $k+2$ and dimension $k$.
By Lemma~\ref{lem:criterion}, we have
$\gsum(\mathcal G)\notin\Sigma_k(\mathcal D)$.
Since $\abs{\mathcal D}=k+2$, \eqref{eq:complement}
gives
\[
 \gsum(\mathcal D)-\gsum(\mathcal G)
 \notin\Sigma_2(\mathcal D).
\]
By the upper bound established in the proof of
Proposition~\ref{prop:two}, we obtain
\[
 k+2\le\frac{N+\abs{E(\Fq)[2]}}{2}
 \le\MEC(2,q),
\]
where $N=\abs{E(\Fq)}$.
Consequently, no nontrivial MDS elliptic code exists
for $k>\MEC(2,q)-2$.

Conversely, choose an elliptic curve $E/\Fq$ on which
the maximal length $\MEC(2,q)$ of MDS elliptic codes
of dimension two is attained.
By Proposition~\ref{prop:codimtwo}, for every integer
$k$ satisfying
\[
 2\le k\le\MEC(2,q)-2,
\]
there exists an MDS elliptic code of length $k+2$
and dimension $k$ on $E$ with
$\Supp(\mathcal G)\subseteq E(\Fq)$.
It follows that
\[
 \MEC(k,q)=\MEC^*(k,q)=k+2
\]
for $\Neven/2-2\le k\le\MEC(2,q)-2$.
This establishes the last two rows of
Table~\ref{tab:main} and shows that a nontrivial
MDS elliptic code of dimension $k$ exists over $\Fq$
if and only if
\[
 2\le k\le\MEC(2,q)-2.
\]

Finally, we determine all possible lengths of
nontrivial MDS elliptic codes for each integer $k$
satisfying $2\le k\le\MEC(2,q)-2$.
Let $C(E,\mathcal D,\mathcal G)$ be an MDS elliptic
code of length $\MEC(k,q)$ and dimension $k$.
For every integer $n$ satisfying
\[
 k+2\le n\le\MEC(k,q),
\]
choose a subset $\mathcal D'\subseteq\mathcal D$
with $\abs{\mathcal D'}=n$.
Since
\[
 \Sigma_k(\mathcal D')\subseteq\Sigma_k(\mathcal D)
 \quad\text{and}\quad
 \gsum(\mathcal G)\notin\Sigma_k(\mathcal D),
\]
we have $\gsum(\mathcal G)\notin\Sigma_k(\mathcal D')$.
By Lemma~\ref{lem:criterion},
$C(E,\mathcal D',\mathcal G)$ is an $[n,k]$ MDS
elliptic code.

Similarly, by starting with an MDS elliptic code of
length $\MEC^*(k,q)$ and dimension $k$ satisfying
$\Supp(\mathcal G)\subseteq E(\Fq)$, we obtain an
$[n,k]$ MDS elliptic code satisfying the same support
restriction for every integer $n$ with
\[
 k+2\le n\le\MEC^*(k,q).
\]
This completes the proof of Theorem~\ref{thm:main}.
\end{proof}

\section{Exact Maximal Lengths for $q<47$}
\label{sec:small}
In this section, we determine the exact values of
$\MEC(k,q)$ and $\MEC^*(k,q)$ for all prime powers
$q<47$ and all admissible dimensions $k$.
By combining mathematical arguments with exhaustive
finite computations, we show that the formulas in
Table~\ref{tab:main} remain valid except for five
pairs $(q,k)$.
For each of these five pairs, we explicitly construct
MDS elliptic codes attaining the corresponding maximal
lengths.
Furthermore, we determine the exact ranges of field
orders for which the formulas in Table~\ref{tab:main}
and the characterization of evaluation sets in
Proposition~\ref{prop:equality} remain valid.

\subsection{Exact Values of $\MEC(k,q)$ and $\MEC^*(k,q)$
for $q<47$}
The following theorem determines the exact values of
$\MEC(k,q)$ and $\MEC^*(k,q)$ for all prime powers
$q<47$ and characterizes the possible dimensions of
nontrivial MDS elliptic codes over $\Fq$.
\begin{theorem}\label{thm:small}
For prime powers $q<47$, the nontrivial MDS elliptic codes are
classified as follows.
\begin{enumerate}
 \item Over $\mathbb F_2$, no nontrivial MDS elliptic code exists.

 \item For every prime power $3\le q<47$, put
 \[
  L_2(q)=\MEC(2,q)=\MEC^*(2,q).
 \]
 In both the restricted and unrestricted settings, a nontrivial MDS
 elliptic code over $\Fq$ of dimension $k$ exists if and only if
 \[
  2\le k\le L_2(q)-2.
 \]
 The values of $\Neven$ and $L_2(q)$ are listed in
 Table~\ref{tab:small-fields}.

 \item For every $3\le k\le L_2(q)-2$, the values of $\MEC(k,q)$ and
 $\MEC^*(k,q)$ are given by Table~\ref{tab:main}, with the five
 replacements listed in Table~\ref{tab:small-exceptions}.
\end{enumerate}
\end{theorem}

\begin{table}[!ht]
\caption{The values of $\Neven$ and $L_2(q)$ for $q<47$}
\label{tab:small-fields}
\centering\small
\renewcommand{\arraystretch}{1.13}
\begin{tabular}{@{}rcr@{\hspace{2.8em}}rcr@{\hspace{2.8em}}rcr@{}}
\toprule
$q$ & $\Neven$ & $L_2(q)$ & $q$ & $\Neven$ & $L_2(q)$
 & $q$ & $\Neven$ & $L_2(q)$\\
\midrule
 2 &  4 & -- & 11 & 18 & 10 & 27 & 38 & 20\\
 3 &  6 &  4 & 13 & 20 & 12 & 29 & 40 & 22\\
 4 &  8 &  5 & 16 & 24 & 13 & 31 & 42 & 22\\
 5 & 10 &  6 & 17 & 26 & 14 & 32 & 44 & 23\\
 7 & 12 &  8 & 19 & 28 & 16 & 37 & 50 & 26\\
 8 & 14 &  8 & 23 & 32 & 18 & 41 & 54 & 28\\
 9 & 16 & 10 & 25 & 36 & 20 & 43 & 56 & 30\\
\bottomrule
\end{tabular}
\end{table}

\begin{table}[!ht]
\caption{The five exceptions to Table~\ref{tab:main} and evaluation sets
attaining both maxima. Each pair is ordered as $(\MEC,\MEC^*)$,
$C_m=\mathbb Z/m\mathbb Z$, and $g$ is the group sum of a defining divisor.}
\label{tab:small-exceptions}
\centering\small
\renewcommand{\arraystretch}{1.18}
\setlength{\tabcolsep}{6pt}
\begin{tabular}{@{}rrccccr@{}}
\toprule
$q$ & $k$ & Table~\ref{tab:main} & Exact pair & $G=E(\Fq)$
 & $\mathcal D\subseteq G$ & $g$\\
\midrule
 4 & 3 & $(5,5)$ & $(6,6)$ & $C_3^2$ & $\{0,1\}\times C_3$ & $(0,1)$\\
 5 & 3 & $(5,5)$ & $(6,6)$ & $C_9$ & $\{0,1\}+3C_9$ & $6$\\
 8 & 4 & $(7,6)$ & $(7,7)$ & $C_{14}$ & $\{0,\ldots,6\}$ & $5$\\
 9 & 4 & $(8,7)$ & $(8,8)$ & $C_4^2$ & $\{0,1\}\times C_4$ & $(0,0)$\\
11 & 6 & $(9,8)$ & $(9,9)$ & $C_{18}$ & $\{0,1,2\}+6C_{18}$ & $15$\\
\bottomrule
\end{tabular}
\end{table}
\subsection{Structure of the Computer-Assisted Proof}
The proof of Theorem~\ref{thm:small} combines mathematical
reductions with exhaustive finite computations.
We outline the computational procedure below and provide
the complete proof in Appendix~\ref{app:finite}.

For $q\le13$, we enumerate all relevant rational-point
groups and evaluation sets.
For $16\le q\le43$, we reduce every possible counterexample
to \eqref{eq:small-cover} to a pair $(R,v)$ satisfying
\eqref{eq:small-R}.
For each such pair, we examine every subset
$A\subseteq G$ with $R\subseteq A$ and
$\abs A=\Neven/2$.

By Lemma~\ref{lem:cyclicstructure}, the candidate groups
include every possible group $E(\Fq)$.
The reduction to restricted $3$-sumsets ensures that
the enumeration covers every possible counterexample.
Finally, explicit constructions on elliptic curves
over $\Fq$ attain the resulting upper bounds.

\subsection{Explicit Constructions for the Five Exceptional Cases}
For each of the five pairs $(q,k)$ listed in
Table~\ref{tab:small-exceptions}, we explicitly construct
an MDS elliptic code attaining the maximal lengths
$\MEC(k,q)$ and $\MEC^*(k,q)$.
In each construction, the defining divisor $\mathcal G$
satisfies $\Supp(\mathcal G)\subseteq E(\Fq)$ and
$\Supp(\mathcal G)\cap\mathcal D=\emptyset$.

\begin{example}[$q=4$ and $k=3$]\label{ex:small-q4}
Let $E$ be the elliptic curve $y^2+y=x^3$ over $\mathbb F_4$,
with $E(\mathbb F_4)\simeq C_3^2$. Under this identification,
take $\mathcal D=\{0,1\}\times C_3$ and
$\mathcal G=2[(2,0)]+[(2,1)]$. Then $\abs{\mathcal D}=6$,
$\deg\mathcal G=3$, and $\gsum(\mathcal G)=(0,1)$.

Put $H=\{0\}\times C_3$. Since
$\mathcal D=H\cup((1,0)+H)$, any three distinct elements of
$\mathcal D$ whose sum lies in $H$ must constitute either
$H$ or $(1,0)+H$. In both cases, their sum is $(0,0)$.
Thus
\[
 \Sigma_3(\mathcal D)\cap H=\{(0,0)\}.
\]
Hence $\gsum(\mathcal G)\notin\Sigma_3(\mathcal D)$, and
Lemma~\ref{lem:criterion} shows that
$C(E,\mathcal D,\mathcal G)$ is a $[6,3,4]_4$ MDS code.
\end{example}

\begin{example}[$q=5$ and $k=3$]\label{ex:small-q5}
Let $E$ be the elliptic curve $y^2=x^3+x+1$ over $\mathbb F_5$,
with $E(\mathbb F_5)\simeq C_9$. Under this identification,
take $\mathcal D=\{0,1\}+3C_9$ and $\mathcal G=3[2]$.
Then $\abs{\mathcal D}=6$, $\deg\mathcal G=3$, and
$\gsum(\mathcal G)=6$.

Put $H=3C_9$. Since $\mathcal D=H\cup(1+H)$,
the same argument as in Example~\ref{ex:small-q4} shows that
any three distinct elements of $\mathcal D$ whose sum lies
in $H$ must constitute either $H$ or $1+H$.
The sums of these two triples are $0$ and $3$, respectively.
Thus $\Sigma_3(\mathcal D)\cap H=\{0,3\}$.
Since $\gsum(\mathcal G)=6\in H$, we have
$\gsum(\mathcal G)\notin\Sigma_3(\mathcal D)$.
By Lemma~\ref{lem:criterion}, $C(E,\mathcal D,\mathcal G)$
is a $[6,3,4]_5$ MDS code.
\end{example}

\begin{example}[$q=8$ and $k=4$]\label{ex:small-q8}
Let $E$ be the elliptic curve $y^2+xy+y=x^3+1$ over
$\mathbb F_8$, with $E(\mathbb F_8)\simeq C_{14}$.
Under this identification, take
$\mathcal D=\{0,1,\ldots,6\}$ and $\mathcal G=3[7]+[12]$.
Then $\abs{\mathcal D}=7$, $\deg\mathcal G=4$, and
$\gsum(\mathcal G)=5$ in $C_{14}$.

For any four distinct elements $x_1,x_2,x_3,x_4\in\mathcal D$,
their sum as integers satisfies
$6\le x_1+x_2+x_3+x_4\le18$.
Since no integer in this interval is congruent to $5$
modulo $14$, we have
$\gsum(\mathcal G)\notin\Sigma_4(\mathcal D)$.
By Lemma~\ref{lem:criterion}, $C(E,\mathcal D,\mathcal G)$
is a $[7,4,4]_8$ MDS code.
\end{example}

\begin{example}[$q=9$ and $k=4$]\label{ex:small-q9}
Let $E$ be the elliptic curve $y^2=x^3+x$ over $\mathbb F_9$,
with $E(\mathbb F_9)\simeq C_4^2$. Under this identification,
take $\mathcal D=\{0,1\}\times C_4$ and
$\mathcal G=4[(2,0)]$. Then $\abs{\mathcal D}=8$,
$\deg\mathcal G=4$, and $\gsum(\mathcal G)=(0,0)$.

If four distinct elements of $\mathcal D$ have first-coordinate
sum zero, they must constitute either $\{0\}\times C_4$
or $\{1\}\times C_4$. In both cases, their second-coordinate
sum is $0+1+2+3=2$ in $C_4$. Hence
$\gsum(\mathcal G)=(0,0)\notin\Sigma_4(\mathcal D)$.
By Lemma~\ref{lem:criterion}, $C(E,\mathcal D,\mathcal G)$
is an $[8,4,5]_9$ MDS code.
\end{example}

\begin{example}[$q=11$ and $k=6$]\label{ex:small-q11}
Let $E$ be the elliptic curve $y^2=x^3+x+3$ over
$\mathbb F_{11}$, with $E(\mathbb F_{11})\simeq C_{18}$.
Under this identification, take
$\mathcal D=\{0,1,2\}+6C_{18}$ and
$\mathcal G=3[3]+[4]+[5]+[15]$.
Then $\abs{\mathcal D}=9$, $\deg\mathcal G=6$, and
$\gsum(\mathcal G)=15$ in $C_{18}$.

Among the triples of distinct elements of $\mathcal D$,
only $\{0,6,12\}$ and $\{2,8,14\}$ have sums congruent
to zero modulo six. Their sums in $C_{18}$ are $0$ and $6$,
respectively. Hence $12\notin\Sigma_3(\mathcal D)$.
Since $\gsum(\mathcal D)=9$, \eqref{eq:complement} gives
\[
 \Sigma_6(\mathcal D)=9-\Sigma_3(\mathcal D).
\]
Consequently, $\gsum(\mathcal G)=15=9-12
\notin\Sigma_6(\mathcal D)$.
By Lemma~\ref{lem:criterion}, $C(E,\mathcal D,\mathcal G)$
is a $[9,6,4]_{11}$ MDS code.
\end{example}

In each of the five constructions, the defining divisor
$\mathcal G$ satisfies $\Supp(\mathcal G)\subseteq E(\Fq)$
and $\Supp(\mathcal G)\cap\mathcal D=\emptyset$.
Thus, the five constructions attain the exact values of both
$\MEC(k,q)$ and $\MEC^*(k,q)$ listed in
Table~\ref{tab:small-exceptions}.

\subsection{Exact Ranges of Validity}

Theorem~\ref{thm:small} allows us to determine the exact
ranges of field orders for which the formulas in
Table~\ref{tab:main} and the characterization of evaluation
sets in Proposition~\ref{prop:equality} remain valid.

The formulas for $\MEC(k,q)$ in Table~\ref{tab:main}
are valid for every prime power $q\ge7$, and the exception
at $(q,k)=(5,3)$ shows that this range is optimal.
Similarly, the formulas for $\MEC^*(k,q)$ in
Table~\ref{tab:main} are valid for every prime power
$q\ge13$, and the exception at $(q,k)=(11,6)$ shows that
this range is also optimal.

By Proposition~\ref{prop:equality} and
\eqref{eq:small-cover}, the evaluation sets of MDS elliptic
codes satisfying $3\le k\le n-3$ and $n=\Neven/2$
are cosets of subgroups of index two in $E(\Fq)$ for
every prime power $q\ge16$.
The following example shows that this conclusion fails
for $q=13$, although the formulas for both $\MEC(k,q)$
and $\MEC^*(k,q)$ in Table~\ref{tab:main} remain valid.

\begin{example}\label{ex:small-rigidity}
Let $E$ be the elliptic curve $y^2=x^3+x$ over
$\mathbb F_{13}$. We have $\abs{E(\mathbb F_{13})}=20$
and $\abs{E(\mathbb F_{13})[2]}=4$.
Thus $E(\mathbb F_{13})\simeq V\times C_5$,
where $V=C_2^2$. Under this identification, take
\[
 \mathcal D=(V\times\{0,1\})\cup\{(0,2),(0,4)\}.
\]
Since the projection of $\mathcal D$ onto $V$ is
surjective, $\mathcal D$ is not contained in any coset
of a subgroup of index two in $E(\mathbb F_{13})$.

If three distinct elements of $\mathcal D$ have
second-coordinate sum $4$ in $C_5$, their second
coordinates must be either $0,0,4$ or $1,1,2$,
up to permutation. In either case, their first-coordinate
sum is the sum of two distinct elements of $V$ and is
therefore nonzero. Hence $(0,4)\notin\Sigma_3(\mathcal D)$.

Choose $\mathcal G=3[(0,3)]$. Then $\deg\mathcal G=3$,
$\Supp(\mathcal G)\cap\mathcal D=\emptyset$, and
$\gsum(\mathcal G)=(0,4)\notin\Sigma_3(\mathcal D)$.
By Lemma~\ref{lem:criterion},
$C(E,\mathcal D,\mathcal G)$ is a $[10,3,8]_{13}$ MDS
code attaining $\MEC(3,13)=\MEC^*(3,13)=10$.
\end{example}


\section{Examples and an Application to Dual Codes}
\label{sec:examples}

In this section, we first illustrate the results of
Theorem~\ref{thm:main} through two examples.
We then apply the exact values of $\MEC(k,q)$ and
$\MEC^*(k,q)$ to study the duals of MDS elliptic codes
whose defining divisors are supported on $\Fq$-rational
points.

\subsection{Examples}

We first illustrate Theorem~\ref{thm:main} over a square
field satisfying Case (E2) of Table~\ref{tab:orders}.

\begin{example}\label{ex:square}
Let $q=17^2=289$. Since
$q+1+\lfloor2\sqrt q\rfloor=324$, Case (E2) of Table~\ref{tab:orders} gives
$N_{\max}^{\mathrm{even}}(289)=324$.
Since $4\mid324$, \eqref{eq:dimtwo} gives
$\MEC(2,289)=\MEC^*(2,289)=164$.
Moreover, $\MEC(158,289)=162$ and $\MEC^*(158,289)=161$,
while $\MEC(k,289)=\MEC^*(k,289)=k+2$ for
$k\in\{160,161,162\}$.

We now construct an MDS elliptic code attaining
$\MEC^*(161,289)=163$.
Consider the elliptic curve $E:y^2=x^3+1$.
Since the map $x\mapsto x^3$ is a permutation of
$\mathbb F_{17}$, we have
$\abs{E(\mathbb F_{17})}=18$.
The $17$-power Frobenius endomorphism $\pi$ has trace
zero, and hence $\pi^2=[-17]$. Consequently,
\[
 E(\mathbb F_{289})=E[18]\simeq C_{18}^2
\]
(see \cite[Ch.~V]{Silverman}).
Under this identification, take
\[
 \mathcal D=
 \Bigl((\{1,\ldots,8\}\times C_{18})
 \cup(\{0,9\}\times\{0,\ldots,9\})\Bigr)
 \setminus\{(0,0)\}.
\]
Then $\abs{\mathcal D}=163$ and $\gsum(\mathcal D)=O$.
Moreover, no two distinct elements of $\mathcal D$
sum to $O$, so $O\notin\Sigma_2(\mathcal D)$.
By \eqref{eq:complement} and Lemma~\ref{lem:criterion},
$C(E,\mathcal D,161[O])$ is a $[163,161,3]_{289}$
MDS code attaining both $\MEC(161,289)$ and
$\MEC^*(161,289)$.
\end{example}

The following example illustrates Case (O1) of Table~\ref{tab:orders}, in which the maximal length
of two-dimensional MDS elliptic codes may be attained
only on elliptic curves with an odd number of rational
points.

\begin{example}\label{ex:trace}
Let $q=5^5=3125$. Then
$q+1+\lfloor2\sqrt q\rfloor=3237$.
The even value $3236$ corresponds to the trace $-110$,
which is divisible by $5$.
Case (O1) of Table~\ref{tab:orders} therefore gives
$N_{\max}^{\mathrm{even}}(3125)=3234$.
The value $3237$, corresponding to the trace $-111$,
is attained.

Since $4\nmid3234$, the maximal length
$\MEC(2,3125)=\MEC^*(2,3125)=1619$ is attained
only on elliptic curves with an odd number of rational
points. Theorem~\ref{thm:main} further shows that
nontrivial MDS elliptic codes over $\mathbb F_{3125}$
exist precisely for the dimensions
$2\le k\le1617$, and
$\MEC(1617,3125)=\MEC^*(1617,3125)=1619$.
\end{example}

\subsection{An Application to Dual Codes}\label{sec:dual}

By the duality formula for algebraic geometry codes,
the dual of an MDS elliptic code is again an MDS elliptic
code. More precisely, let $D=\sum_{P\in\mathcal D}[P]$.
By approximation, we can choose an $\Fq$-rational
differential $\eta$ having a simple pole with residue
one at each $P\in\mathcal D$. Then
\begin{equation}\label{eq:dual}
 C(E,\mathcal D,\mathcal G)^\perp
 =C(E,\mathcal D,D-\mathcal G+(\eta))
\end{equation}
(see \cite[Ch.~II]{Stichtenoth}).

However, the restriction $\Supp(\mathcal G)\subseteq E(\Fq)$
need not be preserved under duality.
The following corollary shows that, in certain cases,
the dual of an MDS elliptic code satisfying this
restriction cannot be realized as an elliptic code
with a defining divisor supported entirely on
$\Fq$-rational points on any elliptic curve over $\Fq$.

\begin{corollary}\label{cor:dual}
Suppose that $q\ge13$ and $\Neven\equiv2\pmod4$.
For every odd integer $k$ satisfying
$3\le k\le\Neven/2-3$, there exists an MDS elliptic
code $C(E,\mathcal D,\mathcal G)$ of length $\Neven/2$
and dimension $k$ with $\Supp(\mathcal G)\subseteq E(\Fq)$.
However, its dual cannot be realized as an elliptic code
$C(E',\mathcal D',\mathcal G')$ with
$\Supp(\mathcal G')\subseteq E'(\Fq)$ on any elliptic
curve $E'$ over $\Fq$.
\end{corollary}

\begin{proof}
Put $n=\Neven/2$. Since $q\ge13$ and $k$ is odd,
Theorems~\ref{thm:main} and~\ref{thm:small} give
$\MEC^*(k,q)=n$.
Hence there exists an MDS elliptic code
$C(E,\mathcal D,\mathcal G)$ of length $n$ and dimension
$k$ with $\Supp(\mathcal G)\subseteq E(\Fq)$.

Since $\Neven\equiv2\pmod4$, both $n$ and $k$ are odd,
and hence $n-k$ is even.
Moreover, $3\le k\le n-3$ implies
$4\le n-k\le n-3$.
By \eqref{eq:dual}, the dual of $C(E,\mathcal D,\mathcal G)$
is an MDS elliptic code of length $n$ and dimension $n-k$.
On the other hand, Theorems~\ref{thm:main}
and~\ref{thm:small} give
\[
 \MEC^*(n-k,q)=n-1.
\]
Therefore, no MDS elliptic code of length $n$ and
dimension $n-k$ can be constructed on any elliptic
curve over $\Fq$ using a defining divisor supported
entirely on $\Fq$-rational points.
This proves the assertion.
\end{proof}

We illustrate Corollary~\ref{cor:dual} with the following
example.

\begin{example}
Let $q=2^9=512$. By Case (E2) of Table~\ref{tab:orders},
we have $N_{\max}^{\mathrm{even}}(512)=558$.
Taking $k=3$ in Corollary~\ref{cor:dual}, we obtain a
$[279,3,277]_{512}$ MDS elliptic code with
$\Supp(\mathcal G)\subseteq E(\mathbb F_{512})$.
Its dual is a $[279,276,4]_{512}$ MDS elliptic code.
However, since $\MEC^*(276,512)=278$, the dual code cannot
be realized on any elliptic curve over $\mathbb F_{512}$
using a defining divisor supported entirely on
$\mathbb F_{512}$-rational points.
\end{example}

\section{Conclusion}\label{sec:conclusion}

We have determined the exact values of $\MEC(k,q)$ and
$\MEC^*(k,q)$ for every finite field $\Fq$ and every
admissible dimension $k$.
The proof combines results on restricted sumsets in finite
abelian groups, explicit constructions of MDS elliptic
codes, and exhaustive finite computations for $q<47$.

We have also identified all five exceptions to the formulas
in Table~\ref{tab:main} and shown that the formulas for
$\MEC(k,q)$ and $\MEC^*(k,q)$ are valid for all prime
powers $q\ge7$ and $q\ge13$, respectively.
Furthermore, for every prime power $q\ge16$,
we have shown that the evaluation set of an MDS
elliptic code of length $n=\Neven/2$ and dimension
$3\le k\le n-3$ is a coset of an index-two subgroup
of $E(\Fq)$.
The example over $\mathbb F_{13}$ shows that
this range of field orders is optimal.

As an application, we have shown that the class of MDS
elliptic codes admitting defining divisors supported
entirely on $\Fq$-rational points is not closed under
duality in general.

\section*{Acknowledgment}

The main mathematical ideas of this work originate
from the authors. ChatGPT (OpenAI) was used to assist
in writing the programs for computational verification
described in the Appendix and provided in the
computational supplement, checking the mathematical
correctness of the proofs, and polishing the language
of the manuscript. The authors take full responsibility
for the correctness of the results and the content
of the manuscript.

The work of Haojie Chen was supported by the National Natural Science Foundation of China under Grant 12441107, the Guangdong Basic and Applied Basic Research Foundation under Grant 2025A1515011764, and the National Key Research and Development Program of China under Grant 2025YFA1017100. The work of Chuangqiang Hu was supported by the National Natural Science Foundation of China under Grant 12441107.

\appendix[Computer-Assisted Proof of Theorem~\ref{thm:small}]
\label{app:finite}

In this appendix, we prove Theorem~\ref{thm:small} by
combining mathematical arguments with exhaustive finite
computations.
For $q\le13$, we enumerate the possible groups
$E(\Fq)$ and their subsets to determine the exact values
of $\MEC(k,q)$ and $\MEC^*(k,q)$.
For $16\le q\le43$, we first establish a covering
property of restricted sumsets by exhaustive computation
and then use this property to derive upper bounds on
the lengths of MDS elliptic codes.
Finally, we construct codes attaining these upper bounds.

\subsection{Exhaustive Enumeration for $q\le13$}

Let $G=E(\Fq)$, $A=\mathcal D$, and $B=G\setminus A$.
By Lemma~\ref{lem:criterion}, an elliptic code
$C(E,\mathcal D,\mathcal G)$ of dimension $k$ is MDS
if and only if
$\gsum(\mathcal G)\notin\Sigma_k(A)$.
Thus, for a given evaluation set $A$, we need to
determine whether there exists a divisor $\mathcal G$
of degree $k$ whose support is disjoint from $A$ and
whose group sum does not belong to $\Sigma_k(A)$.

When no restriction is imposed on $\mathcal G$, every
element $g\in G$ can be realized as the group sum of
such a divisor by the approximation theorem.
When $\Supp(\mathcal G)\subseteq E(\Fq)$ and
$B\ne\varnothing$, Lemma~\ref{lem:divisorsums} shows
that the set of all possible group sums is
$ kz+\langle x-z:x\in B\rangle$
for any $z\in B$.
If $B=\varnothing$, no divisor of positive degree
can satisfy this support restriction.

In both cases, we compute the restricted sumsets
using the following recurrence for $j\ge1$ and $x\notin A$:
\begin{equation}\label{eq:small-dp}
 \Sigma_j(A\cup\{x\})=
 \Sigma_j(A)\cup\bigl(x+\Sigma_{j-1}(A)\bigr),
\end{equation}
with $\Sigma_0(A)=\{O\}$ and
$\Sigma_j(A)=\varnothing$ for $j>\abs A$.

To enumerate the possible groups $E(\Fq)$, we start
with the general Weierstrass equation
\[
 y^2+a_1xy+a_3y=x^3+a_2x^2+a_4x+a_6.
\]
In characteristic two, we enumerate all choices of
$a_1,a_2,a_3,a_4,a_6\in\Fq$.
In characteristic three, completing the square in $y$
reduces the equation to
\[
 y^2=x^3+a_2x^2+a_4x+a_6,
\]
so it suffices to enumerate $a_2,a_4,a_6\in\Fq$.
In characteristic greater than three, a further
translation of $x$ reduces the equation to
$y^2=x^3+a_4x+a_6$, and hence only $a_4$ and $a_6$
need to be enumerated.

In each case, we retain only nonsingular equations.
These reductions ensure that every isomorphism class
of elliptic curves over $\Fq$ is represented by at
least one of the enumerated equations.

For each nonsingular equation, we compute the order
$N$ and exponent $e$ of $E(\Fq)$.
By Lemma~\ref{lem:cyclicstructure},
\[
 E(\Fq)\simeq C_{N/e}\times C_e.
\]
Thus the order and exponent uniquely determine the
isomorphism type of $E(\Fq)$.

The enumeration yields $30\,450$ nonsingular equations
and $29$ distinct isomorphism types of finite abelian
groups across the nine fields with $q\le13$.

Finally, translation reduces the number of evaluation sets. For every
$u\in G$,
\[
 \Sigma_k(A+u)=\Sigma_k(A)+ku.
\]
Moreover, $B$ is replaced by $B+u$, and
\[
 k(z+u)+\bigl\langle (x+u)-(z+u):x\in B\bigr\rangle
 =ku+\Bigl(kz+\langle x-z:x\in B\rangle\Bigr).
\]
These identities show that translation preserves the outcome of both
existence tests: in the unrestricted setting, we test whether
\begin{equation}\label{eq:unrestricted-test}
 G\setminus\Sigma_k(A)\ne\varnothing.
\end{equation}
Under the restriction $\Supp(\mathcal G)\subseteq E(\Fq)$, we test
whether $B\ne\varnothing$ and
\begin{equation}\label{eq:restricted-test}
 \Bigl(kz+\langle x-z:x\in B\rangle\Bigr)
 \setminus\Sigma_k(A)\ne\varnothing
\end{equation}
for some, equivalently every, $z\in B$.

For any $a_0\in A$, choosing $u=-a_0$ gives
$O\in A+u$. Hence it suffices to enumerate evaluation
sets containing $O$.
For each of the $29$ group types, we enumerate all
subsets containing the identity element and apply
the two tests~\eqref{eq:unrestricted-test} and~\eqref{eq:restricted-test} above for every integer
$k$ with $2\le k\le\abs A-2$.
For each group and each dimension, we record the
largest cardinality of an evaluation set satisfying
the corresponding criterion.

Since the two existence criteria depend only on
the group structure, each group type needs to be
examined only once, even if it occurs over several
finite fields.
For each $q$, we then maximize the resulting lengths
over all group types realizable as $E(\Fq)$.

In total, the enumeration examines $2\,820\,487$
subsets containing the identity element and determines
the exact values of $\MEC(k,q)$ and $\MEC^*(k,q)$
for all $39$ admissible pairs $(q,k)$ with $q\le13$.


\subsection{A Covering Property of Restricted Sumsets
for $16\le q\le43$}

For each prime power $16\le q\le43$, put
$h=\Neven/2$.
In each of these fields, we find an elliptic curve
whose number of rational points is the largest even
integer in the Hasse interval.
The corresponding curves are listed in the
computational supplement, and their existence
determines the value of $\Neven$.

To establish upper bounds on the lengths of MDS
elliptic codes, we consider all finite abelian groups
$G=C_a\times C_b$ whose order $N=ab$ lies in the
Hasse interval~\eqref{eq:Hasse} and whose invariant
factors satisfy
\[
 a\mid b,\qquad a\mid(q-1).
\]
By Lemma~\ref{lem:cyclicstructure}, every group
$E(\Fq)$ is included in this collection.
Although some of these groups may not be realizable
as $E(\Fq)$, considering them does not affect the
validity of the resulting upper bounds. In particular, every candidate group of even order
satisfies $N\le2h$.

We first consider MDS elliptic codes of length $n$
and dimension $k$ with $3\le k\le n-3$.
Our aim is to establish the upper bound $n\le h$
and characterize the evaluation sets of codes
of length $h$.

If $N<h$, then every evaluation set has cardinality
less than $h$. Thus it suffices to consider candidate
groups with $N\ge h$.
For every such group $G$, we verify the following
covering property of restricted sumsets:
\begin{equation}\label{eq:small-cover}
\begin{gathered}
 \abs A=h,\qquad
 A\text{ lies in no coset of an index-two subgroup of }G\\
 \Longrightarrow\quad
 \Sigma_j(A)=G\quad\text{for every }3\le j\le h-3.
\end{gathered}
\end{equation}

\subsection{Reduction to Restricted $3$-Sumsets}

Suppose that \eqref{eq:small-cover} fails.
Then there exists a subset $A\subseteq G$ with
$\abs A=h$ which is contained in no coset of a
subgroup of index two in $G$.
Moreover, there exist an integer $j$ and an element
$g\in G$ such that $3\le j\le h-3$ and
$g\notin\Sigma_j(A)$.
By \eqref{eq:complement}, we may assume that
$3\le j\le\lfloor h/2\rfloor$.

We first choose a subset $W\subseteq A$ such that
every subset of $G$ containing $W$ is contained in
no coset of a subgroup of index two.
If $N$ is odd, we take $W=\varnothing$ and $w=0$.

If $N$ is even, let
$\pi:G\longrightarrow G/2G$ be the quotient map.
The cosets of subgroups of index two in $G$ are
precisely the inverse images under $\pi$ of affine
hyperplanes in $G/2G$.
Since $A$ is contained in no such coset,
$\pi(A)$ affinely spans $G/2G$.
Consequently, there exists a subset $W\subseteq A$
such that $\pi(W)$ affinely spans $G/2G$ and
\[
 \abs W\le w:=1+\dim_{\mathbb F_2}(G/2G)\le3.
\]

Among the $\binom h2$ unordered pairs of distinct
elements of $A$, there exists an element $\beta\in G$
which is represented as the sum of at least
\[
 P=\left\lceil\frac{\binom h2}{N}\right\rceil
\]
such pairs.
These pairs are pairwise disjoint, since two pairs
with the same sum and a common element must coincide.

For each integer $j$ with
$3\le j\le\lfloor h/2\rfloor$, let $s_j$ be the
smallest nonnegative integer $s$ for which there
exists a nonnegative integer $t$ satisfying
$j=3+s+2t$. When $t>0$, we also
require
\[
 t+3\le P,\qquad s+2(t+3)+w\le h.
\]
Such a choice always exists, since $t=0$ and
$s=j-3$ satisfy these conditions.

For the given $j$, put $s=s_j$ and let $t$ be the
corresponding integer.
If $t>0$, choose $t+3$ pairwise disjoint pairs
with sum $\beta$, and let $U$ be the union of
their elements.
If $t=0$, put $U=\varnothing$.
Choose $S\subseteq A\setminus(W\cup U)$ with
$\abs S=s$.
The existence of $S$ follows from the inequality
$s+2(t+3)+w\le h$ when $t>0$.
When $t=0$, it follows from
$s=j-3\le\lfloor h/2\rfloor-3$ and $\abs W\le3$.

Put $v=g-\gsum(S)-t\beta$.
We claim that $v\notin\Sigma_3(A\setminus S)$.
Suppose, for contradiction, that there exist three
distinct elements $x,y,z\in A\setminus S$ such that
$x+y+z=v$.

If $t>0$, the elements $x,y,z$ meet at most three
of the $t+3$ chosen pairs.
Hence at least $t$ of these pairs are disjoint
from $\{x,y,z\}$.
Adjoining the elements of these $t$ pairs and
the elements of $S$ to $\{x,y,z\}$ gives
$3+s+2t=j$ distinct elements of $A$ whose sum is
\[
 v+\gsum(S)+t\beta=g.
\]
If $t=0$, adjoining only the elements of $S$
gives the same conclusion.
Both cases contradict $g\notin\Sigma_j(A)$.
Thus $v\notin\Sigma_3(A\setminus S)$.

Finally, put
\[
 b_0=h-\max_{3\le j\le\lfloor h/2\rfloor}s_j.
\]
Since $\abs{A\setminus S}=h-s_j\ge b_0$
and $W\subseteq A\setminus S$, we may delete
further elements outside $W$ to obtain a subset
$R\subseteq A\setminus S$ with $\abs R=b_0$
and $W\subseteq R$.
Indeed, $s_j\le j-3$ gives
$b_0\ge h-\lfloor h/2\rfloor+3>\abs W$.

Since $\Sigma_3(R)\subseteq\Sigma_3(A\setminus S)$,
we have $v\notin\Sigma_3(R)$.
Moreover, the choice of $W$ ensures that $R$
is contained in no coset of a subgroup of index two.

Consequently, for every counterexample $A$ to
\eqref{eq:small-cover}, there exist a subset $R\subseteq A$
and an element $v\in G$ satisfying
\begin{equation}\label{eq:small-R}
\begin{gathered}
 \abs R=b_0,\qquad v\notin\Sigma_3(R),\\
 R\text{ lies in no coset of an index-two subgroup of }G.
\end{gathered}
\end{equation}

\subsection{Verification of the Covering Property}

The preceding reduction shows that it suffices to enumerate
all pairs $(R,v)$ satisfying \eqref{eq:small-R} and then
examine every subset $A\subseteq G$ with $R\subseteq A$
and $\abs A=h$.

Translation reduces the number of elements $v$ that need
to be considered. For every $u\in G$, we have
\[
 \Sigma_3(R+u)=\Sigma_3(R)+3u.
\]
Consequently, $v\notin\Sigma_3(R)$ if and only if
$v+3u\notin\Sigma_3(R+u)$.
Moreover, translation preserves the property of being
contained in no coset of an index-two subgroup of $G$
and the covering properties of restricted sumsets.
Thus, it suffices to consider one representative $v$
from each coset of $3G$ in $G$.

For each representative $v$, we enumerate all subsets
$R$ satisfying \eqref{eq:small-R}.
For each resulting pair $(R,v)$, we examine all subsets
$A\subseteq G$ with $R\subseteq A$ and $\abs A=h$,
and compute $\Sigma_j(A)$ using \eqref{eq:small-dp}
for every integer $j$ with
$3\le j\le\lfloor h/2\rfloor$.
By \eqref{eq:complement}, it suffices to consider
these values of $j$.

Across $325$ pairs $(q,G)$, the computation examines
$24\,044$ pairs $(R,v)$ and $12\,470\,362$ subsets
$A$, counted with multiplicity.
None of these subsets violates \eqref{eq:small-cover}.
Since the preceding reduction and enumeration cover
every possible counterexample, \eqref{eq:small-cover}
holds for all candidate groups.





\subsection{Upper Bounds for All Lengths and Dimensions}

We first use \eqref{eq:small-cover} to show that,
for every subset $A\subseteq G$ with $\abs A=n>h$,
\[
 \Sigma_k(A)=G
 \qquad\text{for every }3\le k\le n-3.
\]

Suppose, for contradiction, that $\Sigma_k(A)\ne G$
for some $3\le k\le n-3$.
Since every coset of an index-two subgroup of $G$
has at most $h$ elements, $A$ is contained in no
such coset.
As in the reduction to restricted $3$-sumsets,
we choose $W\subseteq A$ with $\abs W\le3$ such
that every subset of $G$ containing $W$ is contained
in no coset of an index-two subgroup of $G$.

By \eqref{eq:complement}, replacing $k$ by $n-k$
if necessary, we may assume that
$3\le k\le\lfloor n/2\rfloor$.
Choose $a\in A\setminus W$ and put $A'=A\setminus\{a\}$.
Since $\Sigma_k(A')\subseteq\Sigma_k(A)$, we have
$\Sigma_k(A')\ne G$.
Moreover, since $n>h\ge12$, we have
$3\le k\le\abs{A'}-3$.

Repeating this argument, and applying
\eqref{eq:complement} before each deletion whenever
necessary, we obtain a subset $A_0\subseteq A$
with $\abs{A_0}=h$ and $W\subseteq A_0$ such that
$\Sigma_j(A_0)\ne G$ for some $3\le j\le h-3$.
Since $W\subseteq A_0$, the set $A_0$ is contained
in no coset of an index-two subgroup of $G$.
This contradicts \eqref{eq:small-cover}.

Consequently, Lemma~\ref{lem:criterion} gives
$n\le h$ for every MDS elliptic code of length $n$
and dimension $k$ with $3\le k\le n-3$.

We next consider evaluation sets of size $h$.
If $\Sigma_k(A)\ne G$ for some $3\le k\le h-3$,
then \eqref{eq:small-cover} implies that $A$ is
contained in a coset $u+H$ of an index-two subgroup
$H$ of $G$. Since
\[
 h=\abs A\le\abs{u+H}=\frac N2\le h,
\]
we obtain $N=2h$ and $A=u+H$.

Thus the evaluation set of every MDS elliptic code
of length $h$ and dimension $k$ with
$3\le k\le h-3$ is a coset of an index-two subgroup
of $G$.
Since translation preserves both existence criteria
\eqref{eq:unrestricted-test} and
\eqref{eq:restricted-test}, it suffices to consider
the index-two subgroups themselves.
For every candidate group $G$ of order $2h$,
we enumerate all index-two subgroups $H$ and apply
the two existence criteria to $A=H$ for every
integer $k$ with $3\le k\le h-3$.

Finally, suppose that $k=2$ or $n=k+2$.
By Lemma~\ref{lem:criterion} and
\eqref{eq:complement}, there exists an element
$v\in G$ such that $v\notin\Sigma_2(A)$.

Consider the involution $x\mapsto v-x$ on $G$.
The set $A$ contains at most one element from
each orbit of size two.
The fixed points satisfy $2x=v$, so their number
is either zero or $\abs{G[2]}$.
Consequently,
\[
 n\le\frac{N+\abs{G[2]}}{2}.
\]
For a candidate group $G=C_a\times C_b$, we have
$\abs{G[2]}=\gcd(a,2)\gcd(b,2)$.

Combining the preceding bounds and maximizing over
all candidate groups, we obtain upper bounds on
$\MEC(k,q)$ and $\MEC^*(k,q)$ for every nontrivial
dimension $k$.

\subsection{Constructions Attaining the Upper Bounds}

We now construct MDS elliptic codes attaining the
upper bounds established in the preceding subsection.

For each prime power $16\le q\le43$, we choose
an elliptic curve $E/\Fq$ with
$\abs{E(\Fq)}=2h=\Neven$ such that
\[
 \abs{E(\Fq)[2]}=
 \begin{cases}
  4,&q\text{ is odd and }4\mid\Neven,\\
  2,&\text{otherwise}.
 \end{cases}
\]
The corresponding curves are listed in the
computational supplement.

Let $G=E(\Fq)$, and let $H$ be an index-two subgroup
of $G$.
We first consider the evaluation sets $A=H$ and
$A=H\setminus\{O\}$.

We also choose a subset $T\subseteq G$ containing
every element of $G[2]$ and exactly one element
from each pair $\{x,-x\}$ with $x\ne-x$.
Then
\[
 \abs T=\frac{N+\abs{G[2]}}{2},
 \qquad O\notin\Sigma_2(T).
\]
Fixing an ordering $T=\{t_1,\ldots,t_{\abs T}\}$,
we consider the evaluation sets
$A=\{t_1,\ldots,t_i\}$ for $4\le i\le\abs T$.

For each evaluation set $A$ and every integer
$k$ with $2\le k\le\abs A-2$, we apply the
existence criteria \eqref{eq:unrestricted-test}
and \eqref{eq:restricted-test}.
For each dimension $k$, we record the largest
length attained by these constructions and
compare it with the corresponding upper bound.

For all $216$ admissible pairs $(q,k)$ with
$16\le q\le43$, the constructed MDS elliptic codes
attain the upper bounds on both $\MEC(k,q)$ and
$\MEC^*(k,q)$.
Together with the exhaustive enumeration for
$q\le13$, this determines the exact values of
$\MEC(k,q)$ and $\MEC^*(k,q)$ for all prime
powers $q<47$ and all admissible dimensions $k$.
Comparing these values with Table~\ref{tab:main}
gives Tables~\ref{tab:small-fields}
and~\ref{tab:small-exceptions}.





\par\hfill\qed
\subsection{Implementation and Reproducibility}
The computational supplement contains the exact values
of $\MEC(k,q)$ and $\MEC^*(k,q)$ for all $255$ admissible
pairs $(q,k)$ with $q<47$.
For each maximal length, it records an elliptic curve,
an evaluation set, and the group sum of a defining
divisor attaining that length.
For $\MEC^*(k,q)$, it also provides the coefficients
of a defining divisor $\mathcal G$ satisfying
$\Supp(\mathcal G)\subseteq E(\Fq)$ and
$\Supp(\mathcal G)\cap\mathcal D=\varnothing$.

The accompanying Python and C++ programs reproduce
the computations establishing the upper bounds and
verify the constructions attaining these bounds.
Instructions for reproducing the computations are
provided in the computational supplement.

\bibliographystyle{IEEEtran}
\bibliography{reference}
\end{document}